\documentclass[10pt,twocolumn,letterpaper]{article}

\usepackage[pagenumbers]{cvpr} %

\renewcommand{\paragraph}[1]{{\vspace{1mm}\noindent \bf #1}.}

\definecolor{cvprblue}{rgb}{0.21,0.49,0.74}
\usepackage[breaklinks,colorlinks,allcolors=cvprblue]{hyperref}
\usepackage{cuted}
\def\confName{CVPR}
\def\confYear{2027}

\title{AcouSplat: Feed-Forward Acoustic Gaussian Fields for Novel-View Binaural Synthesis}

\newcommand{\authorentry}[3]{%
  \parbox[c][4.0\baselineskip][c]{0.28\textwidth}{%
    \centering
    \strut #1\\
    \strut #2\\
    {\tt\small\strut #3}%
  }%
}

\author{
\begin{tabular}{@{}ccc@{}}
\authorentry{Hakan Çapuk}{Koç University}{hcapuk20@ku.edu.tr} &
\authorentry{Andrew Bond}{EPFL}{andrew.bond@epfl.ch} &
\authorentry{Oğuz Kağan Hitit}{UCLA}{ohitit@ucla.edu} \\[3.3em]
\authorentry{Gizem Çeliker}{Koç University}{gceliker22@ku.edu.tr} &
\authorentry{Erkut Erdem}{Hacettepe University}{erkut@cs.hacettepe.edu.tr
} &
\authorentry{Aykut Erdem}{Koç University}{aerdem@ku.edu.tr}
\end{tabular}
}

\begin{document}
\maketitle

\begin{strip}
    \centering
    \includegraphics[width=\textwidth]{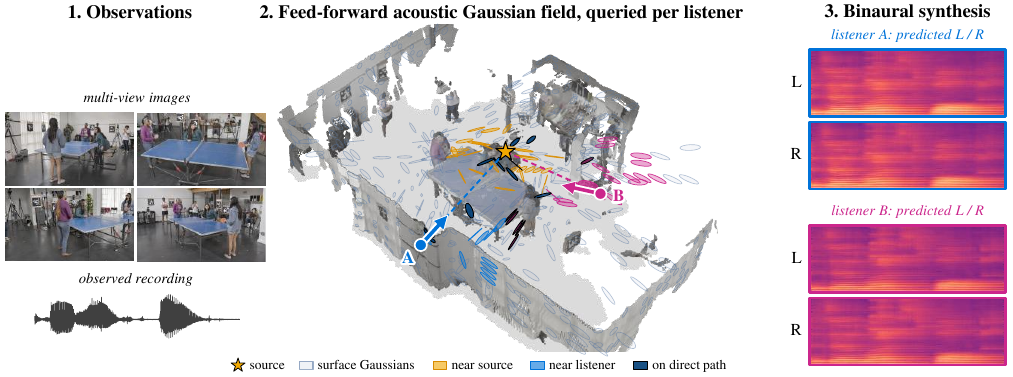}
    \captionof{figure}{\textbf{AcouSplat.}
    Given visual scene observations and an observed audio recording,
    AcouSplat constructs a surface-aligned acoustic Gaussian field
    through feed-forward prediction. The field is queried at different
    listener poses using Gaussian transmittance and spatial aggregation
    to obtain listener-conditioned scene features. These features guide
    the synthesis of binaural audio at each target listener pose.}
    \label{fig:teaser}
    \captionsetup{hypcap=true}
\end{strip}

\begin{abstract}
Novel-view acoustic synthesis (NVAS) generates binaural audio at unseen listener poses from sparse observations. Existing explicit acoustic representations often require scene-specific optimization, while the contribution of scene geometry to acoustic synthesis remains poorly understood. We introduce AcouSplat, a novel framework that constructs visually grounded acoustic Gaussian fields in a feed-forward manner without optimizing the Gaussian representation separately for each scene. Depth-anchored primitives encode learned acoustic attributes and are queried through splatting-style compositing and spatial aggregation to produce listener-conditioned scene features. These features guide a transfer-function decoder that transforms observed audio into the target binaural signal. By varying geometric conditioning while maintaining a shared decoder and synthesis pipeline, we systematically investigate the contribution of explicit scene geometry. Experiments on SoundSpaces-NVAS, Replay-NVAS, and RWAVS demonstrate strong performance against state-of-the-art NVAS baselines, achieving leading results in magnitude reconstruction and binaural level accuracy. Controlled evaluations reveal consistent gains from scene-aligned Gaussian fields on synthetic environments, additional improvements on real-world recordings, and the conditions under which simpler geometric conditioning remains competitive. Our results show the effectiveness of feed-forward Gaussians for novel-view acoustic synthesis and provide insight into the role of explicit geometry in spatial audio modeling.
\textbf{Project page:}
\href{https://cyberiada.github.io/AcouSplat/}{\texttt{cyberiada.github.io/AcouSplat/}}
\end{abstract}
    
\section{Introduction}
\label{sec:intro}

Novel-view acoustic synthesis (NVAS) aims to generate binaural audio at previously unobserved listener positions and orientations. As a listener moves through a scene, the sounds reaching their ears can change in level, reverberation, and left-right balance. Synthesizing these changes requires preserving the underlying audio content while accounting for the spatial relationships among sound sources, surrounding surfaces, and the listener. This motivates acoustic representations that connect scene structure to source-listener configurations and can be reused across listener poses.
Existing NVAS methods use different conditioning inputs and scene representations. Visually grounded approaches condition synthesis on image and viewpoint features~\cite{vigas}, learn scene-specific neural fields~\cite{avnerf}, or incorporate explicit and feed-forward visual geometry~\cite{avcloud,vggnvas}. Gaussian-based approaches such as the visually grounded AV-GS~\cite{avgs} and the audio-only AudioGS~\cite{audiogs} models learn acoustic scene representations by optimizing Gaussian parameters separately for each scene. %

In this work, we introduce \emph{AcouSplat}, a framework that anchors Gaussian primitives to visually observed scene surfaces and predicts their acoustic attributes in a feed-forward pass without directly optimizing Gaussian parameters for each scene. The resulting field is independent of the target listener pose and can be reused across viewpoints. Each planar primitive retains the position, orientation, and spatial extent of its supporting surface patch and carries learned acoustic features and multi-channel opacities. Given a source-listener configuration, we extract scene descriptors through straight-path Gaussian transmittance, pooling around the source and listener, and aggregation along listener-relative directions. An additional query probes source-aware visibility around the listener using wall primitives. These descriptors condition a magnitude-domain decoder that transforms observed audio into target binaural audio.

Beyond constructing a reusable field, we investigate how scene-aligned conditioning contributes to binaural synthesis. Comparisons across existing NVAS methods also reflect differences in their architectures, training procedures, and synthesis mechanisms, making the contribution of scene information difficult to assess. We therefore systematically compare pose descriptors, hand-crafted depth features, and Gaussian-field conditioning under a common decoder architecture, training objective, and waveform synthesis procedure within each dataset. We additionally replace scene-aligned fields with fields from other scenes while retaining the source and listener configuration. These mismatched-scene controls test whether the observed gains depend on the correspondence between the Gaussian representation and the acoustic scene.

We evaluate AcouSplat on SoundSpaces-NVAS~\cite{vigas}, Replay-NVAS~\cite{vigas}, and RWAVS~\cite{avnerf}. Our approach improves magnitude reconstruction and binaural level accuracy over the evaluated learned NVAS baselines. Under a shared decoder and synthesis pipeline, scene-aligned Gaussian fields outperform pose conditioning across all metrics on SoundSpaces-NVAS and improve binaural level accuracy on Replay-NVAS. On RWAVS, source-aware visibility queries improve magnitude reconstruction over pose conditioning, highlighting the value of explicit spatial queries for acoustic synthesis in real environments.

Our contributions are threefold:
\begin{itemize}
    \item We introduce \emph{AcouSplat}, a visually grounded acoustic Gaussian framework that predicts acoustic attributes on surface-aligned primitives in a feed-forward pass, enabling reuse across listener poses without directly optimizing Gaussian parameters for each scene.

    \item We develop source-listener queries that combine Gaussian transmittance, local and directional pooling, and source-aware visibility to condition magnitude-domain binaural synthesis.%

    \item We present comprehensive evaluations across synthetic and real-world NVAS benchmarks, achieving leading results in magnitude reconstruction and binaural level accuracy against strong baselines, and identifying the settings in which acoustic Gaussian representations offer measurable advantages over simpler spatial conditioning.
\end{itemize}

\section{Related Work}
\label{sec:related_work}

\paragraph{Novel-View Acoustic Synthesis}
ViGAS~\cite{vigas} introduced the task using visual features and relative viewpoint information. AV-NeRF~\cite{avnerf} explored joint audio-visual scene synthesis through neural fields. AV-Cloud~\cite{avcloud} introduced an audio-visual cloud representation for viewpoint-dependent audio rendering, and SoundVista~\cite{soundvista} extended novel-view synthesis to ambient sounds. VGG-NVAS~\cite{vggnvas} leveraged feed-forward visual geometry estimation and cross-modal attention for binaural synthesis. AcouSplat uses explicit path, local, and directional queries over a reusable acoustic Gaussian field to condition binaural synthesis.

\begin{table*}[!t]
\centering
\small
\setlength{\tabcolsep}{4pt}
\renewcommand{\arraystretch}{1.1}
\caption{\textbf{Dataset-specific instantiations of AcouSplat.} Geometry is obtained from depth, while acoustic attributes are predicted feed-forward. The phase row applies to the models compared in Sec.~\ref{sec:conditioning_analysis}. The separate reference-fusion branch uses the phase source described in Sec.~\ref{sec:exp_reference}.}
\label{tab:protocols}
\begin{tabular}{@{}p{0.15\textwidth}p{0.25\textwidth}p{0.25\textwidth}@{$\qquad\quad$}p{0.25\textwidth}@{}}
\toprule
 & SoundSpaces-NVAS & Replay-NVAS & RWAVS \\
\midrule
Observed audio & Binaural reference recording & Mono source-proximal recording & Dry mono source signal \\
Geometry & One RGB-D view & VGGT reconstruction from all views of one clip & VGGT reconstruction from 48 training frames \\
Appearance & CNN patch features & Mean primitive colour & Mean primitive colour \\
Source position & Bounding-box estimate & Triangulated from reference views & Provided \\
Configurations & Reference and target & Target & Target \\
Network training & Across scenes & Across scenes & Per scene \\
Phase reconstruction & Fast Griffin-Lim & Fast Griffin-Lim & Source phase \\
\bottomrule
\end{tabular}
\end{table*}

\paragraph{Neural Acoustic Fields}
Neural Acoustic Fields~\cite{naf} represent room impulse responses as continuous functions of source and receiver positions, enabling spatial interpolation of acoustic effects. Few-shot acoustic modeling~\cite{fewshot} further explored predicting environmental acoustics from limited visual and acoustic observations. Recently, Acoustic Volume Rendering~\cite{avr} incorporated propagation-aware rendering into neural impulse response fields, and Versa~\cite{versa} exploited acoustic reciprocity for improved reconstruction. Although these methods demonstrate the benefits of spatially structured acoustic representations, they primarily focus on impulse response estimation. On the other hand, our proposed AcouSplat model operates on observed audio magnitudes, conditioned on features queried from the Gaussian field, to predict target binaural magnitudes.

\paragraph{Gaussian Splatting for Visual and Acoustic Scenes}
3D Gaussian Splatting~\cite{3dgs} represents scenes with anisotropic Gaussian primitives rendered by differentiable splatting, and 2D Gaussian Splatting~\cite{2dgs} replaces them with planar Gaussian disks for geometrically accurate surfaces. Feed-forward variants such as pixelSplat~\cite{pixelsplat} and MVSplat~\cite{mvsplat} predict Gaussians directly from a few images, without per-scene optimization. For acoustics, AV-GS~\cite{avgs} learns audio-guided Gaussian points for binaural conditioning, and AudioGS~\cite{audiogs} reconstructs sound fields without visual input using spectrogram-indexed Gaussians, directional coefficients, and phase correction. Both optimize Gaussian parameters separately for each scene. AV-Surf~\cite{avsurf} extracts rendered images, depth, surface normals, and point-cloud features from an optimized 2D Gaussian reconstruction for acoustic synthesis. AcouSplat derives fixed planar primitives from measured or reconstructed depth and predicts their acoustic attributes in a feed-forward pass, without directly optimizing Gaussian parameters for each scene.%

\paragraph{Visual and Geometric Cues for Acoustics}
Visual and geometric information has long been used to infer acoustics. Image2Reverb~\cite{image2reverb} predicts reverberant impulse responses from images, visual acoustic matching~\cite{avmatching} re-synthesizes audio to match the acoustics of a target scene, and simulators such as SoundSpaces~\cite{soundspaces} render binaural impulse responses from 3D scene geometry using geometric acoustics. Within NVAS, methods use geometry to different degrees, from relative poses~\cite{vigas} and point clouds~\cite{avcloud} to feed-forward visual geometry~\cite{vggnvas}. SOAF~\cite{soaf} derives wall-occlusion priors from a reconstructed neural surface and samples the local acoustic field around the receiver. Phys-NVAS~\cite{physnvas} combines multi-view geometry with vision-language priors about scene layout and materials. Our visibility query uses the transmittance of Gaussian surface primitives. We additionally compare conditioning strategies under a common decoder architecture, training objective, and waveform synthesis procedure within each dataset. Mismatched-scene controls assess how correspondence between the field and the acoustic scene affects synthesis.%

\section{Methodology}
\label{sec:method}

\begin{figure*}[!t]
  \centering
  \includegraphics[width=\textwidth]{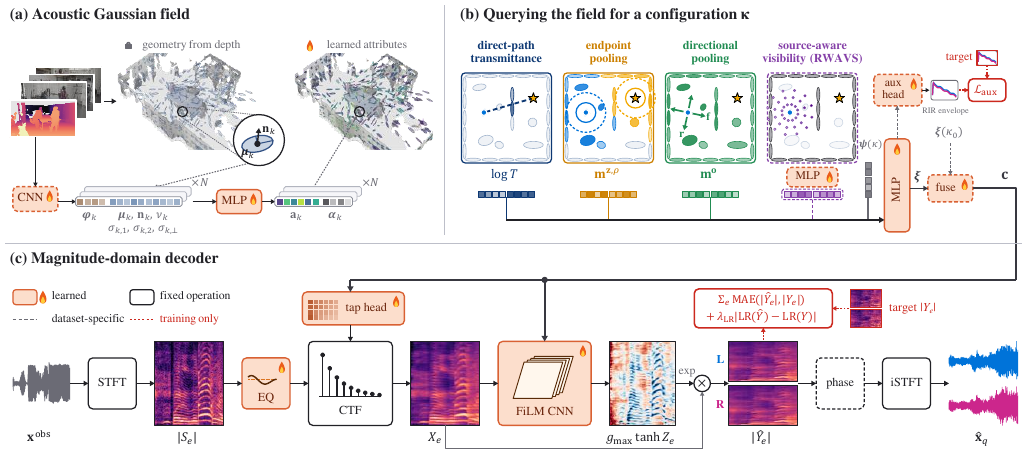}
  \caption{\textbf{Overview of AcouSplat.}
  \textbf{(a)}~Planar Gaussians are built from depth, and a shared MLP predicts acoustic attributes for all primitives in a single forward pass.
  \textbf{(b)}~Four operators query the field for a configuration $\kappa$; together with the pose descriptor $\boldsymbol\psi(\kappa)$, their outputs form the scene code $\mathbf{c}$.
  \textbf{(c)}~The decoder equalizes the observed magnitudes, spreads energy over time with a non-negative CTF whose taps are predicted from $\mathbf{c}$, and refines the result with a bounded, FiLM-conditioned gain.}
  \label{fig:architecture}
\end{figure*}

\subsection{Overview}
\label{sec:method_overview}
AcouSplat synthesizes binaural audio at a target listener pose from an observed recording and visual observations of the scene, in three stages. First, it builds an acoustic Gaussian field: primitive geometry is taken from depth, and a network predicts acoustic attributes for every primitive in a single forward pass (Sec.~\ref{sec:method_gaussians}). The field does not depend on the listener, so it is built once and reused across queries. Second, for a given source and listener, a small set of operators queries the field and summarizes the direct path, the surfaces around the source and the listener, the directional layout around the listener, and, optionally, from which directions the source is visible (Sec.~\ref{sec:method_queries}). Third, the resulting scene code conditions a magnitude-domain decoder that transforms the observed recording into the target binaural signal (Sec.~\ref{sec:method_decoder}). An overview of the entire method, and visualizations of all these stages can be found in Fig.~\ref{fig:architecture}. 

\paragraph{Problem setup}
A configuration $\kappa=(\mathbf{s},\mathbf{p},\mathbf{r},\mathbf{u},\mathbf{f})$ consists of a source position $\mathbf{s}$, a receiver position $\mathbf{p}$, and the receiver's right, up, and forward axes $\mathbf{r},\mathbf{u},\mathbf{f}$, all expressed in a common metric scene frame. Given an observed recording $\mathbf{x}^{\mathrm{obs}}$, the goal is the binaural signal $\hat{\mathbf{x}}_q=(\hat{x}_q^L,\hat{x}_q^R)$ at a target configuration $\kappa_q$. Depending on the dataset, $\mathbf{x}^{\mathrm{obs}}$ is a binaural recording at a reference configuration $\kappa_0$, a mono source-proximal recording, or a dry mono source signal; the source position $\mathbf s$ is provided on RWAVS and estimated from the visual observations on the other two datasets (Table~\ref{tab:protocols}). Throughout, the acoustic attributes and query outputs are learned descriptors trained through the synthesis objective. They are not calibrated absorption parameters, and the queries do not trace reflections or model diffraction.

\subsection{Feed-Forward Acoustic Gaussian Field}
\label{sec:method_gaussians}

\paragraph{Surface primitives}
We partition each depth map into patches and back-project the valid pixels of each patch to the scene frame. The mean of these points gives the primitive centre $\boldsymbol\mu_k$. The eigenvectors of their covariance give two tangent axes $\mathbf t_{k,1},\mathbf t_{k,2}$ and a normal $\mathbf n_k$, oriented towards the originating camera, and the square roots of the eigenvalues give tangent scales $\sigma_{k,1}\geq\sigma_{k,2}$ and a thickness $\sigma_{k,\perp}$. The tangent axes and scales define a planar Gaussian~\cite{2dgs}; the thickness is used only as an input feature. Depth comes from a single RGB-D view or from a feed-forward multi-view reconstruction~\cite{vggt}, depending on the dataset (Sec.~\ref{sec:implementation}).

\paragraph{Attribute prediction}
An MLP, applied to every primitive, maps its geometry and appearance to an acoustic latent $\mathbf a_k\in\mathbb R^{D}$ and an opacity vector $\boldsymbol\alpha_k\in(0,1)^{C}$:
\begin{equation}
(\mathbf a_k,\boldsymbol\alpha_k)=\mathrm{MLP}\big(\boldsymbol{\mu}_k,\mathbf{n}_k,\sigma_{k,1},\sigma_{k,2},\sigma_{k,\perp},\nu_k,\boldsymbol{\phi}_k\big),
\label{eq:token}
\end{equation}
where $\nu_k$ is the fraction of valid depth in a single-view patch or the reconstruction confidence in the multi-view setting, and $\boldsymbol\phi_k$ is an appearance feature (Table~\ref{tab:protocols}). The $C$ opacity channels are learned, not tied to fixed frequency bands. The acoustic field is
\begin{equation}
\mathcal G=\left\{
\left(\boldsymbol\mu_k,\mathbf n_k,\mathbf t_{k,1},\mathbf t_{k,2},
\sigma_{k,1},\sigma_{k,2},\mathbf a_k,\boldsymbol\alpha_k\right)
\right\}_{k=1}^{N},
\label{eq:gaussian_attributes}
\end{equation}
where $N$ is the number of primitives. The geometry is fixed once constructed, and only the network that predicts $\mathbf a_k$ and $\boldsymbol\alpha_k$ is trained, so no Gaussian parameters are optimized for an individual scene. Further details of field construction and spatial querying, together with visualizations across all three datasets, are provided in Sec.~\ref{sec:supp_field} of the supplementary material.
\subsection{Querying the Field}
\label{sec:method_queries}
Four operators turn the field into conditioning for a configuration $\kappa$. Each targets a different acoustic effect.

\paragraph{Direct-path transmittance}
Surfaces between the source and the listener attenuate the direct sound. Following the ray-splat intersection of 2D Gaussian splatting~\cite{2dgs}, a segment from $\mathbf b_0$ to $\mathbf b_1$ meets the plane of primitive $k$ at $\mathbf b_0+\lambda_k(\mathbf b_1-\mathbf b_0)$, with $\lambda_k=\mathbf{n}_k^{\top}(\boldsymbol{\mu}_k-\mathbf{b}_0)/\mathbf{n}_k^{\top}(\mathbf{b}_1-\mathbf{b}_0)$. With $\boldsymbol\Delta_k$ the offset of this intersection from $\boldsymbol\mu_k$, the footprint of the primitive on the segment is
\begin{equation}
\gamma_k(\mathbf b_0,\mathbf b_1)=\exp\!\Big[-\frac{1}{2}\sum_{j=1}^{2}\Big(\frac{\boldsymbol\Delta_k^{\top}\mathbf{t}_{k,j}}{\zeta\,\sigma_{k,j}}\Big)^{\!2}\Big],
\label{eq:gaussian_weight}
\end{equation}
where $\zeta$ widens the footprint, and $\gamma_k=0$ when the segment is nearly parallel to the plane or does not cross it ($\lambda_k\notin[0,1]$). Compositing the learned opacities along the direct path gives a log-transmittance per opacity channel $i$,
\begin{equation}
\log T_i(\mathbf{s},\mathbf{p})=\sum_{k}\log\big(1-\alpha_{k,i}\,\gamma_k(\mathbf s,\mathbf p)\big),
\label{eq:transmittance}
\end{equation}
with $\alpha_{k,i}\gamma_k$ clamped below $1$ for numerical stability.

\paragraph{Endpoint pooling}
Surfaces near the source and the receiver shape the early reflections and the reverberation that reach the listener, even when the direct path is free. Around $\mathbf{z}\in\{\mathbf{s},\mathbf{p}\}$, we pool the latents with area-weighted kernels of radius $\rho$, $w_k=A_k\exp(-\|\boldsymbol{\mu}_k-\mathbf{z}\|^2/2\rho^2)$ with $A_k=\sigma_{k,1}\sigma_{k,2}$:
\begin{equation}
\mathbf{m}^{\mathbf{z},\rho}=\Bigg[\frac{\sum_k w_k\,\mathbf{a}_k}{\sum_k w_k+\epsilon},\;\log\Big(1+\sum_k w_k\Big)\Bigg],
\label{eq:endpoint_pool}
\end{equation}
where the second term measures how much surface is nearby. We use two radii.

\paragraph{Directional pooling}
Level differences between the ears depend on where surfaces lie relative to the listener. Let $\mathbf{d}_k$ be the unit direction from $\mathbf{p}$ to $\boldsymbol{\mu}_k$. For each of the six half-axes $\mathbf o\in\{\pm\mathbf r,\pm\mathbf u,\pm\mathbf f\}$ of the receiver frame, we pool the latents as in Eq.~\eqref{eq:endpoint_pool}, with weights that favour large, nearby surfaces facing the listener in direction $\mathbf o$:
\begin{equation}
w_k^{\mathbf o}=\max\big(0,\mathbf d_k^{\top}\mathbf o\big)^2\,\frac{A_k\,|\mathbf{n}_k^{\top}\mathbf{d}_k|}{\|\boldsymbol{\mu}_k-\mathbf{p}\|^2+\delta^2}.
\label{eq:directional_pool}
\end{equation}
This is a coarse directional summary, not a head-related transfer function.

\paragraph{Source-aware visibility}
When walls separate parts of a scene, it matters from which directions around the listener the source is exposed or obstructed. We therefore place probe points around the listener and measure how visible each probe is from both the listener and the source. The probes summarize occlusion; they are not reflection paths. Visibility is computed through a set $\mathcal W$ of wall primitives, selected by hand-set rules (normals within about $17^{\circ}$ of horizontal, centres between $1$ and $2.2\,\mathrm{m}$ above the floor, and farther than $0.5\,\mathrm{m}$ from the source), using a single fixed opacity $\bar\alpha$ instead of the learned attributes:
\begin{equation}
T_{\mathcal{W}}(\mathbf{b}_0,\mathbf{b}_1)=\prod_{k\in\mathcal{W}}\big(1-\bar{\alpha}\,\gamma_k(\mathbf{b}_0,\mathbf{b}_1)\big).
\label{eq:wall_transmittance}
\end{equation}
Probe points $\mathbf{y}_{m\ell}=\mathbf{p}+\eta_\ell(\cos\theta_m\,\mathbf{f}+\sin\theta_m\,\mathbf{r})$ lie on a polar grid of directions $\theta_m$ and radii $\eta_\ell$ in a horizontal plane through the listener, and form a visibility map
\begin{equation}
v_{m\ell}=\log_{10}\!\Big(\frac{T_{\mathcal{W}}(\mathbf{p},\mathbf{y}_{m\ell})\,T_{\mathcal{W}}(\mathbf{y}_{m\ell},\mathbf{s})}{\|\mathbf{y}_{m\ell}-\mathbf{s}\|^2+\delta^2}+\epsilon\Big).
\label{eq:source_query}
\end{equation}
An MLP embeds the map and the direct-path value $T_{\mathcal{W}}(\mathbf{p},\mathbf{s})$ into a vector that joins the scene code below. We use this query on RWAVS, where the listener moves continuously.

\paragraph{Scene code}
The query outputs, including the visibility embedding when used, are concatenated with a pose descriptor $\boldsymbol\psi(\kappa)$, consisting of the log source distance and the source direction in the receiver frame, plus two depth-visibility statistics on SoundSpaces-NVAS and Fourier features of the receiver position in the scene on the multi-view datasets. An MLP maps them to an embedding $\boldsymbol\xi(\kappa)$. When the observed recording was captured at another receiver (SoundSpaces-NVAS), we encode both the reference configuration $\kappa_0$ and the target configuration $\kappa_q$ and use
\begin{equation}
\mathbf{c}=\mathrm{MLP}\big(\big[\boldsymbol\xi(\kappa_q),\,\boldsymbol\xi(\kappa_0),\,\boldsymbol\xi(\kappa_q)-\boldsymbol\xi(\kappa_0),\,\boldsymbol{\pi}\big]\big),
\label{eq:scene_code}
\end{equation}
where $\boldsymbol{\pi}$ collects the relative target pose and the speaker bounding box, so that the decoder can account for the change of acoustics between the two receivers. With a source-proximal or dry input, $\mathbf{c}=\boldsymbol\xi(\kappa_q)$.

\subsection{Magnitude-Domain Decoder}
\label{sec:method_decoder}
The decoder transforms the magnitudes of the observed recording in two stages: a transfer function that spreads energy over time, and a bounded time-frequency gain that corrects the remaining detail. Let $S_e(f,t)$ be the short-time Fourier transform (STFT) of the observed recording for ear $e\in\{L,R\}$; a mono input is copied to both ears. After a learned equalization $\bar{S}_e(f,t)=10^{\beta_e(f)/20}|S_e(f,t)|$, initialized per target receiver from training statistics on Replay-NVAS, whose receivers are fixed, a non-negative convolutive transfer function (CTF) with $K=40$ taps across frames gives
\begin{equation}
X_e(f,t)=\sum_{\tau=0}^{K-1}h_{e,\tau}(f;\mathbf{c})\,\bar{S}_e(f,t-\tau),\quad h_{e,\tau}\geq0.
\label{eq:ctf}
\end{equation}
The taps are predicted from $\mathbf{c}$ by a softplus head on a coarse frequency grid and initialized to approximate an identity filter. Spanning about $400\,\mathrm{ms}$ at a $10\,\mathrm{ms}$ hop ($232\,\mathrm{ms}$ on RWAVS), the CTF can spread energy in time, as reverberation does, but as a non-negative magnitude filter it cannot represent phase interference. A residual network of dilated convolutional blocks, modulated by $\mathbf{c}$ through FiLM~\cite{film}, takes $\log X$, the interaural log-magnitude ratio, and a frequency coordinate at half frequency resolution, and predicts a per-ear log-gain $Z_e(f,t)$, which is bounded:
\begin{equation}
|\hat{Y}_e(f,t)|=e^{\,g_{\max}\tanh Z_e(f,t)}\,X_e(f,t).
\label{eq:gain}
\end{equation}
The model predicts magnitudes only. On SoundSpaces-NVAS and Replay-NVAS, waveforms are reconstructed with fast Griffin--Lim~\cite{fastgl} initialized with the observed phase. On RWAVS, the predicted magnitudes are combined with the source phase and inverted with the inverse STFT, following AV-NeRF~\cite{avnerf}. Interaural time differences are therefore not modeled explicitly. The scene-conditioning comparisons use the same reconstruction within each dataset.

\paragraph{Training objective}
All variants are trained on linear STFT magnitudes,
\begin{eqnarray}
\mathcal{L}&=&\sum_{e}\mathrm{MAE}\big(|\hat{Y}_e|,|Y_e|\big)+\lambda_{\mathrm{LR}}\big|\mathrm{LR}(\hat{Y})-\mathrm{LR}(Y)\big|\nonumber\\ 
& &+\lambda_{\mathrm{aux}}\mathcal{L}_{\mathrm{aux}},
\label{eq:final_loss}
\end{eqnarray}
where $Y_e$ is the STFT of the ground-truth target signal, $\mathrm{MAE}$ is the mean absolute error over time-frequency bins, $\mathrm{LR}(Y)=10\log_{10}(E_L/E_R)$ is the left--right energy ratio, with $E_e=\sum_{f,t}|Y_e(f,t)|^2$, and $\mathcal{L}_{\mathrm{aux}}$ is the loss of an auxiliary head on $\boldsymbol\xi(\kappa_q)$ that predicts the target RIR energy envelope on SoundSpaces-NVAS; it is omitted on the real datasets (Sec.~\ref{sec:implementation}).

\section{Experiments}
\label{sec:experiments}
We compare AcouSplat with prior methods on three NVAS benchmarks, then analyze scene conditioning and individual components under a shared decoder.

\subsection{Experimental Setup}
\label{sec:dataset}

\paragraph{SoundSpaces-NVAS}
SoundSpaces-NVAS~\cite{vigas} is a synthetic multi-view benchmark comprising RGB-D observations and binaural room impulse responses (RIRs) in indoor environments rendered with SoundSpaces~\cite{soundspaces}. Following ViGAS~\cite{vigas}, we convolve the RIRs with LibriSpeech~\cite{librispeech} speech using one active speaker, remove direct-path delay by cropping each RIR at its first nonzero sample, and high-pass filter speech at $80\,\mathrm{Hz}$. We evaluate one-second segments over all ordered pairs of valid reference and target viewpoints, giving $8{,}376$ samples across eight test environments. Training, validation, and test environments are disjoint.

\paragraph{Replay-NVAS}
Replay-NVAS~\cite{vigas} contains approximately 37 hours of real-world audio-visual recordings from eight viewpoints in an apartment, including reverberation, background noise, and overlapping speakers. We follow the training/validation/test scene split ($28/6/7$) and test-target selection of AV-Cloud~\cite{avcloud} and VGG-NVAS~\cite{vggnvas}. The source-proximal recording serves as the primary audio input, and the talker is never localized from the target camera. Audio is evaluated in one-second segments at $16\,\mathrm{kHz}$.

\paragraph{RWAVS}
RWAVS~\cite{avnerf} contains 13 real-world scenes across four environment types, namely offices, houses, apartments, and outdoor environments. A camera and binaural microphone move around a static source. Following AV-NeRF~\cite{avnerf}, we train a separate model for each scene and synthesize audio at held-out poses from the source recording. We evaluate one-second clips centered on keyframes. Scores are averaged over scenes within each environment type and then over the four types, giving each environment type equal weight.

\paragraph{Baselines and input settings}
We evaluate available baseline implementations on the same samples using a common metric implementation. On SoundSpaces-NVAS, we evaluate the released ViGAS~\cite{vigas} checkpoint and its signal-processing baselines. On Replay-NVAS, we evaluate the released ViGAS and AV-Cloud~\cite{avcloud} checkpoints, retrain VGG-NVAS~\cite{vggnvas} using its released recipe, and adapt AV-NeRF~\cite{avnerf}. We separate source-proximal synthesis from settings with one or five receiver recordings. On RWAVS, we train AV-NeRF, AV-Cloud, and VGG-NVAS per scene with their released recipes and ViGAS, which has no RWAVS release, with ours, and include AV-NeRF's signal-processing references. Additional baseline details are provided in Sec.~\ref{sec:supp_baselines} of the supplementary material.

\paragraph{Reference-audio fusion}
\label{sec:exp_reference}
On Replay-NVAS, recordings of other receivers of the same clip can also be available. For this setting, we train a separate reference-fusion model that predicts $|\hat{Y}|=\chi\odot\sum_{j}w_j\odot Q_{j\to q}|S_j|$, a weighted sum of the STFT magnitudes $|S_j|$ of the reference recordings, each equalized to the target receiver $q$ by $Q_{j\to q}$, with weights $w_j$ normalized over the references and a bounded gain $\chi$. Both $w_j$ and $\chi$ are predicted per ear, frequency, and frame from the receiver identities, the reference--target distances, and the source-proximal magnitude. The model is trained with one to five references and uses the phase of the nearest reference. It does not use the Gaussian field and serves as the counterpart to ViGAS, which also uses another receiver's recording.

\paragraph{Implementation}
\label{sec:implementation}
Table~\ref{tab:protocols} summarizes the inputs, geometry sources, and training regimes. On RWAVS, a separate network is trained per scene, following the benchmark protocol, so feed-forward attribute prediction concerns how the field is constructed rather than a shared cross-scene training regime. The visibility-query settings were fixed before any RWAVS evaluation and not tuned. We use AdamW with learning rate $3\times10^{-4}$ and $\lambda_{\mathrm{LR}}=0.02$, and train for $60$k steps on SoundSpaces-NVAS ($30$k for the analysis in Sec.~\ref{sec:conditioning_analysis}), $20$k on Replay-NVAS, and $4$k per RWAVS scene. The auxiliary RIR-envelope loss ($\lambda_{\mathrm{aux}}=0.005$) is used only on SoundSpaces-NVAS. Architecture settings and further training details are given in Sec.~\ref{sec:supp_implementation} of the supplementary material.

\paragraph{Metrics}
\label{sec:metrics}
Following prior NVAS work~\cite{avcloud,vggnvas}, we report four complementary errors, with lower values indicating better performance. Magnitude spectrogram distance (MAG) sums the mean absolute STFT-magnitude error over the two ears, using a $512$-point FFT, a $400$-sample Hamming window, and a $160$-sample hop. Left-right energy ratio error (LRE) measures the absolute error in the interaural energy ratio, in dB. Energy envelope error (ENV) sums the per-ear root-mean-square errors between Hilbert envelopes. DPAM~\cite{dpam} evaluates perceptual audio similarity using the released CDPAM implementation~\cite{cdpam} on mono downmixes, following prior Replay-NVAS evaluation.

\subsection{Comparisons with Prior Methods}
\label{sec:quantitative_comparisons}

\begin{table}[!t]
\centering
\small
\setlength{\tabcolsep}{4pt}
\caption{\textbf{Quantitative results on SoundSpaces-NVAS.} Bold marks the lowest error in each column.}
\label{tab:soundspaces}
\begin{tabular}{lcccc}
\toprule
Method & MAG$\downarrow$ & LRE$\downarrow$ & ENV$\downarrow$ & DPAM$\downarrow$ \\
\midrule
Copy source & 0.2198 & 1.495 & 0.1079 & 0.1406 \\
DSP~\cite{vigas} & 0.3455 & 2.883 & 0.1618 & 0.2523 \\
TF Estimator + NN~\cite{vigas} & 0.2308 & 1.910 & 0.1027 & 0.2504 \\
ViGAS~\cite{vigas} & 0.1585 & 0.792 & \textbf{0.0802} & \textbf{0.1009} \\
\midrule
Ours (Gaussian field) & \textbf{0.1549} & \textbf{0.739} & 0.0899 & 0.1230 \\
\bottomrule
\end{tabular}%
\end{table}

\paragraph{SoundSpaces-NVAS}
AcouSplat achieves the lowest MAG and LRE among the evaluated methods (Table~\ref{tab:soundspaces}). Relative to ViGAS, MAG decreases from $0.1585$ to $0.1549$ and LRE from $0.792$ to $0.739$. ViGAS obtains lower ENV and DPAM.

\paragraph{Replay-NVAS}
With source-proximal input, both our Gaussian-field and receiver-ID configurations outperform the evaluated learned baselines from prior work on all four metrics (Table~\ref{tab:replay}). Relative to the best prior learned result for each metric, Gaussian-field conditioning reduces MAG by $13.3\%$ and LRE by $26.9\%$. Receiver-ID conditioning obtains the lowest ENV and DPAM.

We separately evaluate fusion when recordings from other Replay-NVAS receivers are available. With one receiver recording and source-proximal conditioning, fusion improves MAG, LRE, and ENV over single-reference ViGAS, which retains lower DPAM. With five receiver recordings, fusion improves all four metrics over reference averaging and reduces MAG by $11.6\%$, from $0.1248$ to $0.1103$.

\begin{table}[!t]
\centering
\footnotesize
\setlength{\tabcolsep}{8pt}
\caption{\textbf{Replay-NVAS results grouped by available receiver recordings.} Bold marks the lowest error within each block.}
\label{tab:replay}
\resizebox{\columnwidth}{!}{%
\begin{tabular}{lcccc}
\toprule
Method & MAG$\downarrow$ & LRE$\downarrow$ & ENV$\downarrow$ & DPAM$\downarrow$ \\
\midrule
\multicolumn{5}{l}{\emph{Input: Source-proximal recording}} \\
Copy (per-receiver EQ) & 0.1713 & 0.533 & 0.0458 & 0.5775 \\
AV-NeRF~\cite{avnerf} & 0.1592 & 0.681 & 0.0450 & 0.2348 \\
AV-Cloud~\cite{avcloud} & 0.1552 & 0.715 & 0.0453 & 0.2670 \\
VGG-NVAS~\cite{vggnvas} & 0.1683 & 1.226 & 0.0480 & 0.2828 \\
Ours (receiver ID) & 0.1369 & 0.522 & \textbf{0.0414} & \textbf{0.1675} \\
Ours (Gaussian field) & \textbf{0.1346} & \textbf{0.498} & 0.0417 & 0.1750 \\
\midrule
\multicolumn{5}{l}{\emph{Input: Recordings of other receivers}} \\
\multicolumn{5}{l}{\emph{-- One  receiver recording}} \\
ViGAS~\cite{vigas} & 0.1461 & 0.694 & 0.0414 & \textbf{0.1448} \\
Ours (reference fusion) & \textbf{0.1310} & \textbf{0.540} & \textbf{0.0399} & 0.1949 \vspace{1pt}\\
\multicolumn{5}{l}{\emph{-- Five  receiver recordings}} \\
Reference mean & 0.1248 & 0.610 & 0.0394 & 0.2486 \\
Ours (reference fusion) & \textbf{0.1103} & \textbf{0.505} & \textbf{0.0380} & 0.1651 \\
\bottomrule
\end{tabular}%
}
\end{table}

\paragraph{RWAVS}
With per-scene training, AcouSplat with Gaussian-field conditioning and source-aware visibility improves all four metrics over AV-NeRF, AV-Cloud, and VGG-NVAS, and all but ENV over ViGAS ($0.1409$ vs.\ $0.1408$; Table~\ref{tab:rwavs}). Its MAG of $0.3340$ improves on the strongest prior learned result of $0.3782$.

\begin{table}[!t]
\centering
\footnotesize
\setlength{\tabcolsep}{3pt}
\caption{\textbf{RWAVS results with per-scene training,} averaged over scenes within each environment type, then over types. $\dagger$ denotes oracle access to ground-truth target energy. Bold marks the best learned model in each column.}
\label{tab:rwavs}
\resizebox{\columnwidth}{!}{%
\begin{tabular}{lcccc}
\toprule
Method & MAG$\downarrow$ & LRE$\downarrow$ & ENV$\downarrow$ & DPAM$\downarrow$ \\
\midrule
Mono-Mono~\cite{avnerf} & 1.5885 & 1.318 & 0.445 & 0.7573 \\
Mono-Energy$^\dagger$~\cite{avnerf} & 0.6125 & 1.318 & 0.160 & 0.5380 \\
Stereo-Energy$^\dagger$~\cite{avnerf} & 0.6076 & 0.000 & 0.159 & 0.5367 \\
\midrule
ViGAS~\cite{vigas} & 0.3826 & 0.952 & \textbf{0.1408} & 0.2791 \\
AV-NeRF~\cite{avnerf} & 0.3887 & 0.920 & 0.1445 & 0.4202 \\
AV-Cloud~\cite{avcloud} & 0.3799 & 0.956 & 0.1447 & 0.2836 \\
VGG-NVAS~\cite{vggnvas} & 0.3782 & 0.882 & 0.1421 & 0.2754 \\
\midrule
Ours (pose) & 0.3368 & \textbf{0.849} & 0.1413 & 0.2589 \\
Ours (Gaussian field + visibility query) & \textbf{0.3340} & 0.855 & 0.1409 & \textbf{0.2587} \\
\bottomrule
\end{tabular}%
}
\end{table}

\begin{figure*}[!t]
\centering
\includegraphics[width=\textwidth]{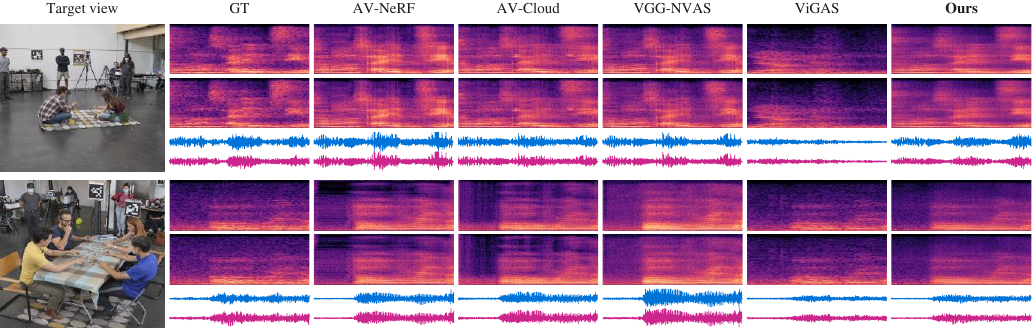}
\caption{\textbf{Examples of binaural synthesis on two Replay-NVAS test targets.} For each example, the first two rows show left- and right-ear magnitude spectrograms. The third row shows the left-ear waveform above the right-ear waveform. These examples illustrate differences in spectral structure, signal level, and temporal envelope.}
\label{fig:qualitative}
\end{figure*}

\subsection{Qualitative Results}
Fig.~\ref{fig:qualitative} illustrates spectral structure and binaural levels on two Replay-NVAS targets. In the first example, AcouSplat more closely follows the target speech structure and left-right level difference, while AV-Cloud smooths the spectrogram and ViGAS underestimates the target level. In the second, AcouSplat more closely follows the ground-truth temporal envelope, while AV-Cloud attenuates the utterance onset and overestimates later energy.

\subsection{Scene Conditioning and Component Analysis}
\label{sec:conditioning_analysis}

\begin{table}[!t]
\centering
\footnotesize
\setlength{\tabcolsep}{3pt}
\caption{\textbf{SoundSpaces-NVAS scene-conditioning comparisons.} Aligned Gaussian field obtains the lowest error on all four metrics.}
\label{tab:ladder_soundspaces}
\resizebox{\columnwidth}{!}{%
\begin{tabular}{lcccc}
\toprule
Scene encoding & MAG$\downarrow$ & LRE$\downarrow$ & ENV$\downarrow$ & DPAM$\downarrow$ \\
\midrule
Pose descriptor & 0.1618 & 0.873 & 0.0920 & 0.1327 \\
Depth features & 0.1590 & 0.812 & 0.0910 & 0.1274 \\
Gaussian field & \textbf{0.1573} & \textbf{0.776} & \textbf{0.0904} & \textbf{0.1240} \\
Gaussian field, mismatched scene & 0.1619 & 0.873 & 0.0922 & 0.1330 \\
\bottomrule
\end{tabular}%
}
\end{table}

\begin{table}[!t]
\centering
\footnotesize
\setlength{\tabcolsep}{3pt}
\caption{\textbf{Replay-NVAS scene-conditioning comparison.} The aligned field achieves the lowest MAG, LRE, and ENV. Bold marks the lowest error in each column.}\label{tab:ladder_replay}
\resizebox{\columnwidth}{!}{%
\begin{tabular}{lcccc}
\toprule
Scene encoding & MAG$\downarrow$ & LRE$\downarrow$ & ENV$\downarrow$ & DPAM$\downarrow$ \\
\midrule
Pose descriptor & 0.1358 & 0.521 & 0.0418 & 0.1722 \\
Gaussian field & \textbf{0.1346} & \textbf{0.498} & \textbf{0.0417} & 0.1750 \\
Gaussian field, mismatched scene & 0.1377 & 0.540 & 0.0418 & \textbf{0.1702} \\
\bottomrule
\end{tabular}%
}
\end{table}

\begin{table}[!t]
\centering
\footnotesize
\setlength{\tabcolsep}{3pt}
\caption{\textbf{RWAVS scene-conditioning comparison}. Each indented mismatched-scene row corresponds to the configuration above it. Bold marks the lowest error.}
\label{tab:ladder_rwavs}
\resizebox{\columnwidth}{!}{%
\begin{tabular}{lcccc}
\toprule
Scene encoding & MAG$\downarrow$ & LRE$\downarrow$ & ENV$\downarrow$ & DPAM$\downarrow$ \\
\midrule
Pose descriptor & 0.3368 & 0.849 & 0.1413 & 0.2589 \\
Gaussian field & 0.3358 & 0.861 & 0.1416 & 0.2587 \\
Gaussian field,  mismatched scene & 0.3350 & 0.855 & 0.1415 & \textbf{0.2576} \\
Gaussian field + visibility query & 0.3340 & 0.855 & \textbf{0.1409} & 0.2587 \\
\quad mismatched scene & \textbf{0.3338} & \textbf{0.848} & 0.1410 & 0.2579 \\
\midrule
Visibility query only & 0.3345 & 0.853 & \textbf{0.1409} & 0.2580 \\
\quad mismatched scene & 0.3351 & \textbf{0.848} & 0.1413 & 0.2584 \\
\bottomrule
\end{tabular}%
}
\end{table}

\begin{table}[!t]
\centering
\footnotesize
\setlength{\tabcolsep}{3pt}
\caption{\textbf{Component ablations of AcouSplat.} All configurations are separately retrained under the same protocol within each dataset, with 30k steps on SoundSpaces-NVAS. Lower MAG and LRE (dB) are better. Bold marks the lowest error in each column.}
\label{tab:ablations}
\resizebox{\columnwidth}{!}{%
\begin{tabular}{lcccccc}
\toprule
 & \multicolumn{2}{c}{SoundSpaces-NVAS} & \multicolumn{2}{c}{Replay-NVAS} & \multicolumn{2}{c}{RWAVS} \\
\cmidrule(lr){2-3}\cmidrule(lr){4-5}\cmidrule(lr){6-7}
Method & MAG$\downarrow$ & LRE$\downarrow$ & MAG$\downarrow$ & LRE$\downarrow$ & MAG$\downarrow$ & LRE$\downarrow$ \\
\midrule
AcouSplat (full model) & \textbf{0.1573} & 0.776 & 0.1346 & \textbf{0.498} & \textbf{0.3340} & 0.855 \\
\midrule
w/o learned attributes & 0.1600 & 0.839 & 0.1344 & 0.515 & 0.3368 & 0.865 \\
w/o directional pooling & 0.1579 & 0.795 & \textbf{0.1339} & 0.525 & 0.3349 & 0.852 \\
w/o CTF & 0.1614 & \textbf{0.773} & 0.1390 & 0.521 & 0.3578 & 0.846 \\
w/o time-frequency gain & 0.1782 & 1.036 & 0.1465 & 0.526 & 0.3717 & \textbf{0.839} \\
\midrule
Pose descriptor only & 0.1618 & 0.873 & 0.1358 & 0.521 & 0.3368 & 0.849 \\
\bottomrule
\end{tabular}%
}
\end{table}

Each configuration is retrained with the same decoder, objective, and waveform reconstruction, varying either the scene conditioning (Tables~\ref{tab:ladder_soundspaces}--\ref{tab:ladder_rwavs}) or a single component (Table~\ref{tab:ablations}). Pose-only conditioning computes the scene embedding from $\boldsymbol\psi(\kappa)$ alone. Depth features add free-space and occupancy statistics, receiver identity supplies $\mathbf c$ from a learned receiver embedding, and visibility-only conditioning uses wall primitives with fixed opacity and no learned attributes. Mismatched-scene controls use a field from another scene with the same source and receiver configuration, testing field--scene correspondence rather than geometry in isolation. For the component ablations, fixed attributes set the latents to zero and the opacities to $0.5$, the CTF is reduced to a single tap, and the residual gain is removed by setting $g_{\max}=0$. The conditioning configurations and component ablations are detailed in Sec.~\ref{sec:supp_conditioning} of the supplementary material.

\paragraph{Scene conditioning}
On SoundSpaces-NVAS, the aligned field improves all four metrics over pose, depth, and mismatched-scene conditioning, reducing MAG by $2.8\%$ and LRE by $11.1\%$ relative to pose, while the mismatched field returns to pose-level errors. On Replay-NVAS, the benefit is concentrated in binaural level: LRE decreases from $0.521$ (pose) and $0.540$ (mismatched) to $0.498$, while the mismatched field obtains lower DPAM. On RWAVS, source-aware visibility reduces MAG from $0.3358$ to $0.3340$, but all conditioning variants are within $1\%$ in MAG, and aligned and mismatched fields perform similarly ($0.3340$ and $0.3338$).

\paragraph{Components}
Decoder components have the largest effect on magnitude. Removing the residual gain increases MAG by $13.3\%$, $8.8\%$, and $11.3\%$ on the three datasets, and reducing the CTF to a single tap increases it by $2.6\%$, $3.3\%$, and $7.1\%$. The field components mainly affect binaural level. Fixing the attributes increases LRE from $0.776$ to $0.839$ on SoundSpaces-NVAS and from $0.498$ to $0.515$ on Replay-NVAS, and removing directional pooling increases it to $0.795$ and $0.525$. On RWAVS, fixed attributes yield the same MAG as pose-only conditioning.

\section{Conclusion}
\label{sec:conclusion}
We presented AcouSplat, a framework for novel-view acoustic synthesis that predicts acoustic attributes on surface-aligned Gaussian primitives without optimizing the primitives individually for each scene. The resulting field can be queried across listener poses to condition a magnitude-domain decoder. Across three benchmarks, our model improves magnitude reconstruction over the evaluated learned baselines. Comparisons under a shared decoder and synthesis pipeline show that scene-aligned fields improve all evaluated metrics over pose conditioning on SoundSpaces-NVAS, while providing smaller gains concentrated in binaural level accuracy on Replay-NVAS. On RWAVS, learned attributes alone offer little improvement, and source-aware visibility yields only small magnitude gains, with all conditioning variants within $1\%$ in MAG. These findings highlight the importance of how geometry is queried, alongside the choice of scene representation. Our current formulation does not explicitly model interaural timing, and magnitude improvements do not consistently yield perceptual gains. Extending the framework with phase-aware synthesis and evaluating transfer to unseen real environments are important directions for future work.

\paragraph{LLM usage} Claude~\citep{claude} was used to help write and refine the project code, run experiments, and helped with polishing the paper's figures, tables, and text. Google Deep Review~\citep{deepreview}, Gemini~\citep{gemini} GPT6-Astra~\citep{astra} and Claude was used to obtain feedback on the paper. All content was reviewed and finalized by the authors.

\paragraph{Acknowledgements} This research was supported in part by the KUIS AI Center Research Awards to Andrew Bond and Hakan Çapuk. Aykut Erdem acknowledges funding from the TÜBİTAK 2247-A Program under Award 123C550.

{
    \small
    \bibliographystyle{ieeenat_fullname}
    \bibliography{main}

@String(CVPR= {IEEE Conf. Comput. Vis. Pattern Recog.})

@String(ICCV= {Int. Conf. Comput. Vis.})

@String(TOG= {ACM Trans. Graph.})

@String(ICASSP=	{ICASSP})

@String(AAAI = {AAAI})

@String(CVPR  = {CVPR})

@String(ICCV  = {ICCV})

@String(TOG   = {ACM TOG})

@article{vigas,
  title={Novel-View Acoustic Synthesis},
  author={Changan Chen and Alexander Richard and Roman Shapovalov and Vamsi Krishna Ithapu and Natalia Neverova and Kristen Grauman and Andrea Vedaldi},
  journal={2023 IEEE/CVF Conference on Computer Vision and Pattern Recognition (CVPR)},
  year={2023},
  pages={6409-6419}
}

@article{avnerf,
  title={Av-nerf: Learning neural fields for real-world audio-visual scene synthesis},
  author={Liang, Susan and Huang, Chao and Tian, Yapeng and Kumar, Anurag and Xu, Chenliang},
  journal={Advances in Neural Information Processing Systems},
  volume={36},
  pages={37472--37490},
  year={2023}
}

@article{avcloud,
  title={AV-Cloud: Spatial Audio Rendering Through Audio-Visual Cloud Splatting},
  author={Ming-Fei Chen and Eli Shlizerman},
  journal={Advances in Neural Information Processing Systems 37},
  year={2024}
}

@article{soundvista,
  title={SoundVista: Novel-View Ambient Sound Synthesis via Visual-Acoustic Binding},
  author={Ming-Fei Chen and Israel Dejene Gebru and Ishwarya Ananthabhotla and Christian Richardt and Dejan Markovic and Jacob Sandakly and Steven Krenn and Todd Keebler and Eli Shlizerman and Alexander Richard},
  journal={2025 IEEE/CVF Conference on Computer Vision and Pattern Recognition (CVPR)},
  year={2025},
  pages={8331-8341}
}

@InProceedings{vggnvas,
    author    = {Polra, Jay and Chauhan, Dhwanil and Huang, Wenjun and Toth, Kyle and Wang, Xianhui and Ni, Yang},
    title     = {Visual Geometry Grounded Novel-View Acoustic Synthesis},
    booktitle = {Proceedings of the IEEE/CVF Conference on Computer Vision and Pattern Recognition (CVPR) Workshops},
    month     = {June},
    year      = {2026},
    pages     = {7435-7444}
}

@article{naf,
  title={Learning neural acoustic fields},
  author={Luo, Andrew and Du, Yilun and Tarr, Michael and Tenenbaum, Josh and Torralba, Antonio and Gan, Chuang},
  journal={Advances in Neural Information Processing Systems},
  volume={35},
  pages={3165--3177},
  year={2022}
}

@article{fewshot,
  title={Few-shot audio-visual learning of environment acoustics},
  author={Majumder, Sagnik and Chen, Changan and Al-Halah, Ziad and Grauman, Kristen},
  journal={Advances in Neural Information Processing Systems},
  volume={35},
  pages={2522--2536},
  year={2022}
}

@article{avr,
  title={Acoustic volume rendering for neural impulse response fields},
  author={Lan, Zitong and Zheng, Chenhao and Zheng, Zhiwei and Zhao, Mingmin},
  journal={Advances in Neural Information Processing Systems},
  volume={37},
  pages={44600--44623},
  year={2024}
}

@article{versa,
  title={Resounding acoustic fields with reciprocity},
  author={Lan, Zitong and Hao, Yiduo and Zhao, Mingmin},
  journal={Advances in Neural Information Processing Systems},
  volume={38},
  pages={87218--87243},
  year={2025}
}

@inproceedings{dpam,
  title={A Differentiable Perceptual Audio Metric Learned from Just Noticeable Differences},
  author={Pranay Manocha and Adam Finkelstein and Richard Zhang and Nicholas J. Bryan and Gautham J. Mysore and Ze-Yu Jin},
  booktitle={Interspeech},
  year={2020}
}

@article{2dgs,
  title={2D Gaussian Splatting for Geometrically Accurate Radiance Fields},
  author={Binbin Huang and Zehao Yu and An-Pei Chen and Andreas Geiger and Shenghua Gao},
  journal={ACM SIGGRAPH 2024 Conference Papers},
  year={2024}
}

@article{3dgs,
  title={3D Gaussian Splatting for Real-Time Radiance Field Rendering},
  author={Bernhard Kerbl and Georgios Kopanas and Thomas Leimkuehler and George Drettakis},
  journal={ACM Transactions on Graphics (TOG)},
  year={2023},
  volume={42},
  pages={1 - 14}
}

@article{pixelsplat,
  title={PixelSplat: 3D Gaussian Splats from Image Pairs for Scalable Generalizable 3D Reconstruction},
  author={David Charatan and Sizhe Lester Li and Andrea Tagliasacchi and Vincent Sitzmann},
  journal={2024 IEEE/CVF Conference on Computer Vision and Pattern Recognition (CVPR)},
  year={2023},
  pages={19457-19467}
}

@inproceedings{mvsplat,
  title={MVSplat: Efficient 3D Gaussian Splatting from Sparse Multi-View Images},
  author={Donny Y. Chen and Hao-Fei Xu and Chuanxia Zheng and Bo-Han Zhuang and Marc Pollefeys and Andreas Geiger and Tat-Jen Cham and Jian-Fei Cai},
  booktitle={European Conference on Computer Vision},
  year={2024}
}

@article{avgs,
  title={Av-gs: Learning material and geometry aware priors for novel view acoustic synthesis},
  author={Bhosale, Swapnil and Yang, Haosen and Kanojia, Diptesh and Deng, Jiankang and Zhu, Xiatian},
  journal={Advances in Neural Information Processing Systems},
  volume={37},
  pages={28920--28937},
  year={2024}
}

@article{audiogs,
  title={AudioGS: Spectrogram-Based Audio Gaussian Splatting for Sound Field Reconstruction},
  author={Bi, Chunhao and Zhong, Houqiang and Xu, Zhixin and Song, Li and Cheng, Zhengxue},
  journal={arXiv preprint arXiv:2604.08967},
  year={2026}
}

@article{avsurf,
  title={AV-Surf: Surface-enhanced geometry-aware novel-view acoustic synthesis},
  author={Baek, Hadam and Shin, Hannie and Seo, Jiyoung and Kim, Chanwoo and Kim, Saerom and Kim, Hyeongbok and Kim, Sangpil},
  journal={arXiv preprint arXiv:2503.12806},
  year={2025}
}

@inproceedings{soaf,
  title={Soaf: Scene occlusion-aware neural acoustic field},
  author={Gao, Huiyu and Ma, Jiahao and Ahmedt-Aristizabal, David and Nguyen, Chuong and Liu, Miaomiao},
  booktitle={2026 IEEE/CVF Winter Conference on Applications of Computer Vision (WACV)},
  pages={4097--4107},
  year={2026},
  organization={IEEE}
}

@inproceedings{physnvas,
  title={Physics-Aware Novel-View Acoustic Synthesis with Vision-Language Priors and 3D Acoustic Environment Modeling},
  author={Fan, Congyi and Guan, Jian and Lin, Youtian and Xu, Dongli and Ye, Tong and Zhu, Qiaoxi and Feng, Pengming and Wang, Wenwu},
  booktitle={ICASSP 2026-2026 IEEE International Conference on Acoustics, Speech and Signal Processing (ICASSP)},
  pages={22742--22746},
  year={2026},
  organization={IEEE}
}

@inproceedings{image2reverb,
  title={Image2reverb: Cross-modal reverb impulse response synthesis},
  author={Singh, Nikhil and Mentch, Jeff and Ng, Jerry and Beveridge, Matthew and Drori, Iddo},
  booktitle={2021 IEEE/CVF International Conference on Computer Vision (ICCV)},
  pages={286--295},
  year={2021},
  organization={IEEE}
}

@inproceedings{avmatching,
  title={Visual acoustic matching},
  author={Chen, Changan and Gao, Ruohan and Calamia, Paul and Grauman, Kristen},
  booktitle={2022 IEEE/CVF Conference on Computer Vision and Pattern Recognition (CVPR)},
  pages={18836--18846},
  year={2022},
  organization={IEEE}
}

@inproceedings{soundspaces,
  title={Soundspaces: Audio-visual navigation in 3d environments},
  author={Chen, Changan and Jain, Unnat and Schissler, Carl and Gari, Sebastia Vicenc Amengual and Al-Halah, Ziad and Ithapu, Vamsi Krishna and Robinson, Philip and Grauman, Kristen},
  booktitle={European conference on computer vision},
  pages={17--36},
  year={2020},
  organization={Springer}
}

@inproceedings{fastgl,
  title={A fast Griffin-Lim algorithm},
  author={Perraudin, Nathana{\"e}l and Balazs, Peter and S{\o}ndergaard, Peter L},
  booktitle={2013 IEEE workshop on applications of signal processing to audio and acoustics},
  pages={1--4},
  year={2013},
  organization={IEEE}
}

@inproceedings{film,
  title={Film: Visual reasoning with a general conditioning layer},
  author={Perez, Ethan and Strub, Florian and De Vries, Harm and Dumoulin, Vincent and Courville, Aaron},
  booktitle={Proceedings of the AAAI conference on artificial intelligence},
  volume={32},
  number={1},
  year={2018}
}

@inproceedings{cdpam,
  title={CDPAM: Contrastive learning for perceptual audio similarity},
  author={Manocha, Pranay and Jin, Zeyu and Zhang, Richard and Finkelstein, Adam},
  booktitle={ICASSP 2021-2021 IEEE International Conference on Acoustics, Speech and Signal Processing (ICASSP)},
  pages={196--200},
  year={2021},
  organization={IEEE}
}

@inproceedings{librispeech,
  title={Librispeech: an asr corpus based on public domain audio books},
  author={Panayotov, Vassil and Chen, Guoguo and Povey, Daniel and Khudanpur, Sanjeev},
  booktitle={2015 IEEE international conference on acoustics, speech and signal processing (ICASSP)},
  pages={5206--5210},
  year={2015},
  organization={IEEE}
}

@inproceedings{vggt,
  title={Vggt: Visual geometry grounded transformer},
  author={Wang, Jianyuan and Chen, Minghao and Karaev, Nikita and Vedaldi, Andrea and Rupprecht, Christian and Novotny, David},
  booktitle={2025 IEEE/CVF Conference on Computer Vision and Pattern Recognition (CVPR)},
  pages={5294--5306},
  year={2025},
  organization={IEEE}
}

@misc{claude,
  author       = {{Anthropic}},
  title        = {Claude Opus 5.5},
  year         = {2026},
  howpublished = {\url{https://www.anthropic.com/claude-opus-5-5}},
  note         = {Large language model. Accessed November 2026}
}

@misc{gemini,
  author       = {{Google DeepMind}},
  title        = {Gemini 3.1 Pro},
  year         = {2026},
  howpublished = {\url{https://deepmind.google/models/gemini/}},
  note         = {Large language model. Accessed November 2026}
}

@misc{deepreview,
  author       = {{Google Research}},
  title        = {Analyzing Technical Documents with {Deep Review}},
  year         = {2026},
  howpublished = {\url{https://research.google/blog/analyzing-technical-documents-with-deep-review/}},
  note         = {Accessed November 2026}
}

@misc{astra,
  author       = {{OpenAI}},
  title        = {{GPT-6 Astra: A New Generation of Intelligence}},
  year         = {2026},
  howpublished = {\url{https://openai.com/index/gpt-6-astra/}}
}
}

\maketitlesupplementary

\renewcommand{\thesection}{\Alph{section}}
\renewcommand{\theHsection}{supp.\Alph{section}}
\renewcommand{\theHsubsection}{supp.\Alph{section}.\arabic{subsection}}

\counterwithin{figure}{section} 
\counterwithin{table}{section} 

\setcounter{section}{0}
\setcounter{figure}{0}
\setcounter{table}{0}

\section{Implementation and Training Details}
\label{sec:supp_implementation}

We detail the architecture, training procedure, and implementation choices underlying the main-paper results. Unless stated otherwise, all conditioning variants and ablations within a dataset use the same optimization and waveform-reconstruction protocols. Dataset-specific settings are summarized in Table~\ref{tab:supp_training}; field construction and queries are described in Sec.~\ref{sec:supp_field}.

\paragraph{Acoustic attribute prediction}
For Replay-NVAS and RWAVS, each primitive is represented by its scene-centered position (scaled by $0.2\,\mathrm{m}^{-1}$), surface normal, two tangent scales, thickness, scene-standardized reconstruction confidence, and mean color. A three-layer MLP with hidden width $64$ and GELU activations predicts an acoustic latent $\mathbf a_k\in\mathbb R^{16}$ and eight opacity logits from these features. A sigmoid maps the logits to $\boldsymbol\alpha_k\in(0,1)^8$. We initialize the opacity bias to $-2$, giving $\alpha_{k,i}\approx0.12$ and initially low attenuation. SoundSpaces-NVAS instead uses an image-conditioned encoder. A lightweight convolutional network extracts patch appearance features from the $128\times128$ reference RGB image. These features are combined with primitive geometry into a $64$-dimensional token. A two-layer MLP predicts the same $16$-dimensional latent and eight opacity channels.

\paragraph{Scene conditioning}
On Replay-NVAS and RWAVS, the $23$-dimensional pose descriptor $\boldsymbol\psi(\kappa)$ contains log source distance, source direction in the receiver frame, receiver position relative to the scene center, and four-octave Fourier features of the horizontal receiver coordinates. The Gaussian queries produce $178$ features: eight log-transmittances and ten $17$-dimensional pooled descriptors (four endpoint and six directional). RWAVS additionally uses a two-layer MLP of width $128$ to encode its source-aware visibility map, comprising $32$ directions, six radii, and direct-path visibility, into $64$ features. We concatenate the available descriptors, apply layer normalization, and pass the result through a three-layer MLP of width $128$ to obtain $\mathbf c\in\mathbb R^{128}$. The receiver-identity model in Table~3 of the main paper instead uses learned $64$-dimensional receiver embeddings. Its CTF taps are learned separately for each ear and frequency bin but shared across clips. This model has $0.37$M parameters and is trained for $30$k steps. On SoundSpaces-NVAS, a three-layer MLP of width $128$ embeds each configuration into $\boldsymbol\xi(\kappa)\in\mathbb R^{128}$. The reference and target embeddings are then combined into $\mathbf c$ as in Eq.~(9) of the main paper.

\paragraph{Magnitude-domain decoder}
All models use a $512$-point STFT with $257$ frequency bins. The learned equalization $\beta_e(f)$ is initialized to $0\,\mathrm{dB}$ for each ear and frequency bin. Replay-NVAS includes an additional equalization term for each target receiver. We initialize this term to the $\ell_1$-optimal gain estimated from training recordings, using the weighted median of target-to-source magnitude ratios, and refine it during training. The same initial gains are used for the per-receiver equalized-copy baseline in Table~3 of the main paper.

The $40$ CTF taps in Eq.~(10) of the main paper are predicted from $\mathbf c$ at $129$ frequency bins, interpolated linearly to $257$ bins, and made nonnegative with a softplus. We set the prediction weights to zero and choose the biases so that $h_{e,0}=1$ and $h_{e,\tau}=10^{-3}$ for $\tau>0$. Thus, the initial CTF is close to the identity. The residual-gain network first projects four input channels to $48$ channels using a $3\times3$ convolution, followed by six residual blocks. Each block contains group normalization with eight groups, GELU activations, and two $3\times3$ convolutions with temporal dilation. The dilation factors across the blocks are $1,2,4,8,1,2$. FiLM~\cite{film} parameters predicted from $\mathbf c$ modulate the activations after the first convolution in each block. A final $1\times1$ convolution predicts the per-ear log-gain, which is bilinearly upsampled from half to full frequency resolution. Setting $g_{\max}=2.5$ bounds the multiplicative gain in Eq.~(11) to approximately $\pm21.7\,\mathrm{dB}$. We also initialize the FiLM parameters and final prediction layer to zero. The decoder therefore starts near an equalized copy of the observed magnitudes, rather than an unconstrained prediction.

\begin{table}[t]
\centering
\footnotesize
\setlength{\tabcolsep}{3pt}
\caption{\textbf{Training settings for each dataset.} The CTF span corresponds to $K=40$ taps at the dataset-specific STFT hop size. Parameter counts refer to the Gaussian-field models in the main paper, including the visibility-query branch on RWAVS.}
\label{tab:supp_training}
\resizebox{\columnwidth}{!}{%
\begin{tabular}{@{}lccc@{}}
\toprule
 & SoundSpaces-NVAS & Replay-NVAS & RWAVS \\
\midrule
Sample rate & $16\,\mathrm{kHz}$ & $16\,\mathrm{kHz}$ & $22.05\,\mathrm{kHz}$ \\
Segment length & $1\,\mathrm{s}$ & $1\,\mathrm{s}$ & $1\,\mathrm{s}$ \\
STFT window / hop & Hamming 400/160 & Hamming 400/160 & Hann 512/128 \\
CTF span & $400\,\mathrm{ms}$ & $400\,\mathrm{ms}$ & $232\,\mathrm{ms}$ \\
Batch size & 16 & 12 & 16 \\
Training steps & 60k & 20k & 4k per scene \\
Warm-up steps & 500 & 500 & 200 \\
Parameters & 2.35M & 1.74M & 1.78M \\
\bottomrule
\end{tabular}%
}
\end{table}

\paragraph{Losses and auxiliary supervision}
We compute the objective in Eq.~(12) of the main paper on predicted STFT magnitudes, before waveform reconstruction. The magnitude loss averages absolute errors over time and frequency for each ear and then sums the two values. For the left-right energy-ratio term, a constant of $10^{-5}$ stabilizes the energy calculations. SoundSpaces-NVAS also uses an auxiliary head to predict the target RIR energy-time envelope. A two-layer MLP of width $256$ takes $\boldsymbol\xi(\kappa_q)$ and predicts the envelope in dB for two ears, $12$ frequency bands, and $80$ time frames. We train it with a masked mean-squared error and initialize its output bias to the mean envelope in the training set. Replay-NVAS and RWAVS do not use this auxiliary loss.

\paragraph{Optimization and sampling}
We use AdamW with learning rate $3\times10^{-4}$ and weight decay $10^{-4}$. A linear warm-up is followed by cosine decay to zero, and gradients are clipped to a norm of $1.0$. Table~\ref{tab:supp_training} lists the batch sizes and numbers of warm-up and training steps. For Replay-NVAS, each mini-batch draws targets from one scene, with scenes sampled in proportion to their number of training targets. This requires querying only one scene field per optimization step. On SoundSpaces-NVAS, we standardize features using statistics estimated from a warm-up sample of training batches. RWAVS models use the same optimization settings, with separate training for all $13$ scenes.

\paragraph{Waveform reconstruction}
For SoundSpaces-NVAS and Replay-NVAS, we reconstruct waveforms using $50$ iterations of fast Griffin--Lim~\cite{fastgl}. We initialize the phase from the binaural reference recording on SoundSpaces-NVAS and from the source-proximal recording copied to both ears on Replay-NVAS. RWAVS instead combines the predicted magnitudes with the source phase before inverse STFT, following AV-NeRF~\cite{avnerf}. Within each dataset, all conditioning variants and ablations use the same reconstruction procedure.

\paragraph{Reference-audio fusion}
The Replay-NVAS reference-fusion model in Sec.~4.1 of the main paper uses six convolutional residual blocks with $48$ channels at half frequency resolution. The equalization $Q_{j\to q}$ is defined for each reference--target receiver pair, ear, and frequency bin. We initialize it with the $\ell_1$-optimal magnitude-ratio gain estimated from the training scenes, then learn a log-gain correction that starts at zero. A softmax over references produces the fusion weights $w_j$ for each ear, frequency bin, and time frame. A separate head predicts a bounded residual gain $\chi=\exp(0.5\tanh(\cdot))$, corresponding to approximately $\pm4.3\,\mathrm{dB}$. Both heads are initialized to zero, making the initial output the mean of the equalized reference magnitudes.

The fusion network is conditioned on receiver identities, normalized reference--target distances, and the source-proximal magnitudes. For each training example, we randomly choose between one and five reference recordings from the same clip, excluding the target receiver. The same network can therefore process varying numbers of references at test time. It has $0.35$M parameters and is trained for $30$k steps with batch size $12$, using the same optimizer and magnitude-domain objective but no auxiliary loss. At inference, we select either the nearest receiver or the five nearest receivers. Waveforms are reconstructed with $50$ iterations of fast Griffin--Lim, initialized from the phase of the nearest reference.

\paragraph{Computational cost}
Each model is trained on a single NVIDIA A40 GPU. Training takes approximately $1.5$ hours for the $60$k-step SoundSpaces-NVAS model, $28$ minutes for Replay-NVAS, and $15$ minutes per RWAVS scene. The reference-fusion model takes approximately $50$ minutes. These measurements exclude evaluation and geometric reconstruction. For multi-view datasets, geometry is reconstructed once per scene before training.

\section{Baseline Details}
\label{sec:supp_baselines}
We describe the baselines used in Tables~2-4 of the main paper. All methods are evaluated on matched samples with the metrics in Sec.~\ref{sec:supp_evaluation}. When available, we use released checkpoints and inference code. For methods without a released implementation or a dataset-specific adaptation, we follow the published procedure and document the necessary changes below.

\paragraph{Additional related methods}
We do not include AV-GS~\cite{avgs}, AV-Surf~\cite{avsurf}, AudioGS~\cite{audiogs}, SOAF~\cite{soaf}, and Phys-NVAS~\cite{physnvas} in our quantitative comparisons because their implementations were not publicly available at the time of our experiments. Moreover, published MAG scores differ substantially in scale even for shared baselines, indicating differences in evaluation protocols that preclude direct numerical comparison. Independently reimplementing these methods would introduce further uncertainty. We therefore prioritize reproducible comparisons on identical test samples using consistent metric implementations, rather than combining results obtained under potentially incompatible protocols.

\subsection{SoundSpaces-NVAS}

\paragraph{Copy source}
We use the reference-view binaural recording unchanged as the target-view prediction.

\paragraph{DSP}
We reproduce the DSP baseline from the ViGAS implementation~\cite{vigas}. The reference-view head-related transfer function (HRTF) is first inverted with Wiener regularization. We then apply the HRTF at the source azimuth and distance relative to the target viewpoint. As in ViGAS, we assume zero elevation, use the ground-truth speaker position, and apply a distance gain of $0.2/\max(0.2,d)$. Because the HRTF set used by ViGAS was not released, we use the public MIT KEMAR HRTFs resampled to $16\,\mathrm{kHz}$.

\paragraph{TF Estimator + NN}
ViGAS~\cite{vigas} describes TF Estimator + NN but does not release its implementation. For each training pair, we estimate an ear-specific Wiener transfer function between the reference and target STFTs. Each estimate is indexed by the source and target positions in the reference frame and their relative yaw. At test time, we apply the transfer function of the nearest training configuration to the reference recording.

\paragraph{ViGAS}
We evaluate the released SoundSpaces-NVAS checkpoint with the inputs expected by its data loader. These include the reference binaural audio and RGB image, the target pose relative to the reference, and the active-speaker bounding box.

\subsection{Replay-NVAS}

All Replay-NVAS comparisons use the $315$ test targets specified by the AV-Cloud protocol~\cite{avcloud}.

\paragraph{Copy (per-receiver EQ)}
We scale the source-proximal recording using the target-receiver-specific, frequency-dependent gains estimated from the training scenes (Sec.~\ref{sec:supp_implementation}). The gains are applied separately to each ear, and we reconstruct the waveforms with the source-proximal phase.

\paragraph{AV-NeRF}
AV-NeRF~\cite{avnerf} has no released Replay-NVAS adaptation. We therefore train one model across the training scenes, matching the cross-scene evaluation setting. Its audio input is the source-proximal recording. To account for the moving talker, we express listener coordinates relative to the talker position triangulated from the reference views, as in AcouSplat. The orientation input is the angle between the receiver heading and the talker direction. We extract ResNet-18 features from the receiver RGB image and its VGGT~\cite{vggt} depth map. We follow the AV-NeRF training recipe, using Adam with learning rate $5\times10^{-4}$, weight decay $10^{-4}$, batch size $32$, and $100$ epochs, with linear warm-up and exponential learning-rate decay. We evaluate the final epoch and combine the predicted magnitudes with the source-proximal phase to reconstruct waveforms, as in AV-NeRF.

\paragraph{AV-Cloud}
We use the released Replay-NVAS checkpoint and inference code. The released model outputs $15{,}875$ samples per segment; following its official evaluation, we trim the target recordings to the same length.

\paragraph{VGG-NVAS}
We retrain VGG-NVAS~\cite{vggnvas} with the released geometry-extraction scripts and Replay-NVAS recipe, training one model across all training scenes for $100$ epochs.

\paragraph{ViGAS}
We evaluate the released Replay-NVAS checkpoint on the matching test scenes. For each target, ViGAS receives the binaural recording from the nearest of the five reference receivers, matching the input used in the single-reference fusion experiment. Input processing follows its data loader, including resampling to $16\,\mathrm{kHz}$, a $150\,\mathrm{Hz}$ high-pass filter, the relative target pose, and the speaker bounding box in the reference image. The released inference code uses the ground-truth target recording to correct output polarity. To assess the effect of this target-dependent step, we also evaluated a target-independent polarity correction and obtained identical MAG, LRE, and ENV values.

\paragraph{Reference mean}
We apply the fixed pairwise gains used to initialize $Q_{j\to q}$ (Sec.~\ref{sec:supp_implementation}) to all five reference-magnitude spectrograms and average the results. We reconstruct waveforms with $20$ Griffin--Lim iterations, starting from the phase of the nearest reference.

\paragraph{Evaluation-time alignment}
AV-Cloud, VGG-NVAS, and ViGAS use GCC-PHAT alignment to the target recording within $\pm200$ samples in their released evaluation procedures. We also follow this practice for our AV-NeRF adaptation. Because this alignment uses the ground-truth target waveform, it is not available at inference time. We retain it for these baselines in the main-paper comparison to follow their released evaluation protocols. Neither AcouSplat nor our reference-fusion model uses target-based alignment. As shown in Table~\ref{tab:supp_alignment}, omitting alignment increases MAG by at most $2.0\%$, ENV by at most $1.3\%$, and DPAM by at most $0.6\%$, and leaves the ranking among these baselines unchanged on all four metrics.

\begin{table}[t]
\centering
\footnotesize
\setlength{\tabcolsep}{4pt}
\caption{\textbf{Effect of target-based temporal alignment on Replay-NVAS baselines.} All methods are evaluated on the same $315$ test targets. ``With alignment'' follows the released baseline procedures, which align predictions to the ground-truth target within $\pm200$ samples. The main paper reports these aligned baseline scores; AcouSplat and our reference-fusion model do not use target-based alignment. Lower is better.}
\label{tab:supp_alignment}
\resizebox{\columnwidth}{!}{
\begin{tabular}{@{}lcccccccc@{}}
\toprule
 & \multicolumn{4}{c}{With alignment} & \multicolumn{4}{c}{Without alignment} \\
\cmidrule(lr){2-5}\cmidrule(lr){6-9}
Method & MAG & LRE & ENV & DPAM & MAG & LRE & ENV & DPAM \\
\midrule
AV-NeRF~\cite{avnerf} & 0.1592 & 0.681 & 0.0450 & 0.2348 & 0.1623 & 0.682 & 0.0454 & 0.2353 \\
AV-Cloud~\cite{avcloud} & 0.1552 & 0.715 & 0.0453 & 0.2670 & 0.1573 & 0.715 & 0.0455 & 0.2687 \\
VGG-NVAS~\cite{vggnvas} & 0.1683 & 1.226 & 0.0480 & 0.2828 & 0.1716 & 1.230 & 0.0486 & 0.2842 \\
ViGAS~\cite{vigas} & 0.1461 & 0.694 & 0.0414 & 0.1448 & 0.1469 & 0.694 & 0.0414 & 0.1450 \\
\bottomrule
\end{tabular}%
}
\end{table}

\subsection{RWAVS}

On RWAVS, we evaluate all methods on one-second clips centered on held-out keyframes. 

\paragraph{Signal-processing references}
The three signal-processing references in AV-NeRF~\cite{avnerf} are not released, so we implement them from their published definitions. Mono-Mono copies the dry source signal to both ears. Mono-Energy scales both channels according to the mean channel energy of the target, while Stereo-Energy matches the target energy separately for each ear. Mono-Energy and Stereo-Energy are oracle references: both require the evaluated target clip's ground-truth energy and are not inference-time methods.

\paragraph{AV-NeRF}
We train a separate AV-NeRF model for each scene with the official code for $100$ epochs. The training uses Adam with learning rate $5\times10^{-4}$, weight decay $10^{-4}$, and batch size $32$. The learning rate warms up over the first $10\%$ of training and then decays exponentially to $1\%$ of its initial value.

\paragraph{AV-Cloud}
AV-Cloud is trained separately for each scene with its released RWAVS recipe. We use AdamW with learning rate $5\times10^{-4}$, weight decay $10^{-4}$, batch size $6$, and exponential learning-rate decay by a factor of ten over $100$ epochs. The point clouds are reconstructed with COLMAP. We use $256$ anchor points, as in the released RWAVS checkpoints, because the preprocessing file required for the default configuration is unavailable. The released AV-Cloud evaluation predicts the clip preceding each keyframe; here, all methods are evaluated on centered clips for a matched comparison.

\paragraph{VGG-NVAS}
We extract geometry features using the released VGG-NVAS scripts and train one model per scene for $100$ epochs with the official RWAVS recipe. We evaluate the same keyframe-centered clips used for the other methods.

\paragraph{ViGAS}
ViGAS has no official RWAVS adaptation. We retain its architecture and objective while adapting its inputs to RWAVS. Since the dataset has no binaural recording at the source viewpoint, we copy the dry source signal into both input channels and process it at $22.05\,\mathrm{kHz}$. The source is a loudspeaker without a camera, so we express the listener position and heading relative to the source direction in a source-centered, gravity-aligned frame. We use the listener-view image and omit the speaker bounding box. The model is trained separately for each scene with AcouSplat's optimization settings (Sec.~\ref{sec:supp_implementation}) to match its training budget.

\section{Conditioning and Ablation Setups}
\label{sec:supp_conditioning}

Tables~5-7 of the main paper compare scene-conditioning strategies, and Table~8 evaluates AcouSplat components. Each variant is trained independently using the dataset-specific objective, optimization, and waveform-reconstruction protocol in Sec.~\ref{sec:supp_implementation}. Conditioning comparisons change the input descriptors and their encoders as required; component ablations modify only the stated component.

\subsection{Scene-Conditioning Variants}

\paragraph{Pose descriptor}
The pose-only variant computes the scene code from $\boldsymbol\psi(\kappa)$ without querying the Gaussian field. On Replay-NVAS and RWAVS, we use the $23$-dimensional descriptor in Sec.~\ref{sec:supp_implementation} and the same layer-normalized MLP design as in the field-conditioned models. On SoundSpaces-NVAS, the reference and target configurations are represented by log source distance and source direction in the receiver frame. Unlike the full-model descriptor, the SoundSpaces-NVAS pose-only variant excludes the two depth-derived visibility statistics to ensure that the control uses no scene geometry. The configuration embeddings are combined as in Eq.~(9) of the main paper. Here, $\boldsymbol\pi$ contains the target position and relative yaw in the reference frame, the estimated speaker position, and the speaker bounding box. Source localization is held fixed across variants. It uses the speaker box on SoundSpaces-NVAS, triangulated reference-view positions on Replay-NVAS, and the provided source position on RWAVS.

\paragraph{Depth features}
The SoundSpaces-NVAS depth variant adds fixed geometric features to pose conditioning. We back-project the reference depth map into an occupancy grid with $0.2\,\mathrm{m}$ voxels and measure free-space distance along eight horizontal and two vertical rays from both the source and receiver. The features include the mean, minimum, maximum, and vertical distances. At the receiver, we also measure free distance to the right, left, front, and back, along with the right--left difference. Other features describe the occupied fraction of the direct source--receiver path, whether that path is blocked, and the number of occupied voxels within $1$ and $2\,\mathrm{m}$ of each endpoint. Because a single view does not cover the entire scene, we also record how much of each ray and the direct path lies in the observed region. Unobserved space is treated as free when computing occupancy. All statistics are hand-crafted from the same depth observation used to construct the Gaussian field. The pose and depth configuration encoders use a hidden width of $220$ to approximately match the parameter count of the Gaussian-field encoder.

\paragraph{Gaussian field}
The Gaussian-field variant combines the pose descriptor with direct-path transmittance, endpoint pooling, and directional pooling over the surface-aligned primitives (Sec.~3.3 of the main paper). It does not include source-aware visibility, which is evaluated separately on RWAVS.

\paragraph{Receiver identity}
Replay-NVAS uses the same eight fixed receivers across scenes. The receiver-identity model conditions the decoder on learned receiver embeddings, without the pose descriptor or Gaussian field (Sec.~\ref{sec:supp_implementation}). This control measures the predictive value of fixed receiver identity, including receiver-specific recording characteristics, without explicit geometric conditioning.

\paragraph{Source-aware visibility}
For RWAVS, we query transmittance through wall primitives with fixed opacity $\bar\alpha=0.5$ (Sec.~3.3 of the main paper). Adding the resulting visibility descriptor to Gaussian-field conditioning gives the full RWAVS model. The \emph{visibility only} variant combines it with the pose descriptor instead, using the Gaussian geometry but neither learned acoustic attributes nor their pooled features.

\paragraph{Mismatched-scene controls}
The Replay-NVAS and RWAVS mismatched-scene controls keep the audio and source--receiver configuration unchanged but substitute a field reconstructed from another scene. On Replay-NVAS, a fixed derangement assigns each scene a different reconstruction, with separate permutations for the training/validation and test sets. We align the floor heights before querying the replacement field. On RWAVS, the model for scene $s$ uses primitives from scene $(s\bmod 13)+1$ in that scene's coordinate frame during both training and evaluation. When source-aware visibility is used, we take the wall primitives from the same replacement scene and align them to the evaluated scene's floor height. These controls retain the same field-query operations while removing the correspondence between the reconstructed geometry and the acoustic scene.

\paragraph{Interpretation on RWAVS}
RWAVS follows a per-scene training protocol, and none of the evaluated baselines trains a shared cross-scene model on this dataset. AV-NeRF~\cite{avnerf}, AV-Cloud~\cite{avcloud}, and VGG-NVAS~\cite{vggnvas} are trained per scene in their released RWAVS recipes, and ViGAS~\cite{vigas}, which has no official RWAVS adaptation, is trained in the same way (Sec.~\ref{sec:supp_baselines}). Each network is trained for a single scene with a fixed source and Gaussian field. In AcouSplat, per-scene training does not involve optimizing individual Gaussian attributes. Instead, a shared attribute predictor generates the field in a feed-forward pass, although its network weights are learned separately for each RWAVS scene. Consequently, the field queries vary deterministically with listener pose, even when the field comes from another scene. A network may therefore exploit these features as an additional spatial encoding without necessarily relying on their acoustic interpretation. This offers a possible explanation for the similar performance of aligned and mismatched fields in Table~7 of the main paper, although it does not establish that the network memorizes the replacement field.

Table~\ref{tab:supp_rwavs_types} breaks down these results by environment type. The Gaussian-field variants show no consistent advantage from scene alignment. Visibility-only conditioning is a partial exception, with the aligned field achieving lower MAG in all four environment types and in $10$ of the $13$ scenes, although the overall improvement is only about $0.2\%$. These results suggest a modest benefit from scene-aligned wall visibility, but do not establish that the learned field attributes capture scene-specific acoustics under per-scene training. Unlike RWAVS, SoundSpaces-NVAS and Replay-NVAS train shared models across scenes, providing complementary evidence about scene conditioning. Evaluating a shared RWAVS model on held-out scenes would be needed to assess cross-scene generalization in this setting. However, RWAVS contains only $13$ scenes, with two to five per environment type. Holding out scenes would therefore leave limited training data for learning cross-scene
generalization. We leave this evaluation to future work.

\begin{table}[t]
\centering
\footnotesize
\setlength{\tabcolsep}{3pt}
\caption{\textbf{RWAVS scene-conditioning results by environment type.} MAG is averaged over two training seeds and the scenes within each environment type. The overall result averages the four types, following the main-paper evaluation. Indented rows use a mismatched scene's field. Lower is better.}
\label{tab:supp_rwavs_types}
\resizebox{\columnwidth}{!}{%
\begin{tabular}{@{}lccccc@{}}
\toprule
Scene encoding & Office & House & Apartment & Outdoor & All \\
\midrule
Pose descriptor & 0.2828 & 0.3643 & 0.4656 & 0.2342 & 0.3368 \\
Gaussian field & 0.2835 & 0.3635 & 0.4631 & 0.2331 & 0.3358 \\
\quad mismatched scene & 0.2830 & 0.3632 & 0.4625 & 0.2314 & 0.3350 \\
Gaussian field + visibility query & 0.2818 & 0.3622 & 0.4613 & 0.2308 & 0.3340 \\
\quad mismatched scene & 0.2812 & 0.3621 & 0.4614 & 0.2307 & 0.3338 \\
\midrule
Visibility query only & 0.2818 & 0.3625 & 0.4612 & 0.2326 & 0.3345 \\
\quad mismatched scene & 0.2820 & 0.3627 & 0.4622 & 0.2334 & 0.3351 \\
\bottomrule
\end{tabular}%
}
\end{table}

\subsection{Component Ablations}

For SoundSpaces-NVAS and Replay-NVAS, the ablations start from the full Gaussian-field model. For RWAVS, they start from the model that also includes source-aware visibility. We retrain every variant under the same dataset protocol while retaining the other field queries, scene-code dimensionality, and synthesis procedure.

\paragraph{Without learned attributes}
We bypass the attribute predictor, assigning each primitive a zero acoustic latent and opacity $0.5$ in all eight channels. Geometry and the query operators are unchanged. This jointly removes learned latents and opacities; it does not separate their individual effects.

\paragraph{Without directional pooling}
We set the six listener-relative directional pooling outputs to zero while keeping direct-path transmittance and both source- and receiver-centered endpoint pooling.

\paragraph{Without CTF}
We restrict the convolutive transfer function in Eq.~(10) of the main paper to one tap. It still provides a scene-conditioned, frequency-dependent gain but can no longer spread magnitude energy across preceding frames.

\paragraph{Without time-frequency gain}
We disable the residual time-frequency correction by setting $g_{\max}=0$ in Eq.~(11) of the main paper. The resulting prediction is the equalized, CTF-filtered magnitude.

\paragraph{Pose descriptor only}
Table~8 of the main paper also includes the pose-only configuration described above, trained under the same dataset protocol for comparison.

\section{Evaluation Protocol and Metrics}
\label{sec:supp_evaluation}
We specify the test samples, aggregation, and metrics used in Sec.~4 of the main paper. Within each dataset, all methods share the evaluation samples and metric implementation. Model development uses the SoundSpaces-NVAS validation environments, Replay-NVAS validation scenes, and RWAVS training data.

\subsection{Test Samples and Aggregation}

\paragraph{SoundSpaces-NVAS}
We evaluate $8{,}376$ one-second samples drawn from eight held-out environments. They cover all ordered pairs of valid reference and target viewpoints under the rendering protocol in Sec.~4.1 of the main paper. We average each metric over the samples.

\paragraph{Replay-NVAS}
Following the evaluation protocol of AV-Cloud~\cite{avcloud} and VGG-NVAS~\cite{vggnvas}, we evaluate $315$ one-second targets at $16\,\mathrm{kHz}$. Their released evaluation code selects every third clip from the dataset metadata, which contains no entries for SC-1093. Consequently, the evaluation covers six of the seven designated test scenes. We retain this selection to ensure matched comparisons across methods. Each metric is averaged over these targets. For reference fusion, we evaluate the same trained model with either one or five reference recordings.

\paragraph{RWAVS}
We use the standard AV-NeRF~\cite{avnerf} held-out-pose split and extract one-second clips centered on each test keyframe. A clip is zero-padded if it extends beyond the recording and excluded if less than $0.5\,\mathrm{s}$ of audio is available. We average errors first over clips in a scene, then over scenes of the same environment type, and finally over the four types with equal weight. The groups are offices (scenes 1-5), houses (6-8), apartments (9-11), and outdoor environments (12-13).

\subsection{Evaluation Metrics}

Let $x_e$ and $\hat{x}_e$ be the ground-truth and synthesized waveforms for ear $e\in\{L,R\}$. We compute each metric per sample, then aggregate it as described above. Lower is better for all metrics.

\paragraph{Magnitude spectrogram distance (MAG)}
Denote the ground-truth STFT magnitude by $M_e(f,t)$ and the magnitude used to evaluate the prediction by $\hat{M}_e(f,t)$. MAG is the sum of the mean absolute magnitude errors for the two ears:
\begin{equation}
\mathrm{MAG}
= \sum_{e\in\{L,R\}}\frac{1}{FT}
\sum_{f,t}\left|\hat{M}_e(f,t)-M_e(f,t)\right|,
\end{equation}
where $F$ and $T$ are the numbers of frequency bins and time frames. On SoundSpaces-NVAS and Replay-NVAS, we compute both magnitudes from the evaluated waveforms with a $512$-point FFT, a $400$-sample Hamming window, and a $160$-sample hop. This agrees with the released AV-Cloud~\cite{avcloud} and VGG-NVAS~\cite{vggnvas} evaluators, which we checked on the evaluated targets. RWAVS follows AV-NeRF, using a $512$-point FFT, a $512$-sample Hann window, and a $128$-sample hop at $22.05\,\mathrm{kHz}$.

\paragraph{Left-right energy ratio error (LRE)}
LRE measures the discrepancy between predicted and ground-truth interaural energy balance. With 
\begin{equation}
\mathrm{LR}(x)
=10\log_{10}\!\left(\frac{E_L(x)+\epsilon}{E_R(x)+\epsilon}\right),
\qquad \epsilon=10^{-5}.
\end{equation}
The reported error is
\begin{equation}
\mathrm{LRE}=\big|\mathrm{LR}(\hat{x})-\mathrm{LR}(x)\big|,
\end{equation}
expressed in dB.

\paragraph{Energy envelope error (ENV)}
ENV measures the difference between the temporal envelopes of predicted and ground-truth audio. Let $\mathcal{A}(x)$ be the analytic signal obtained by taking the Hilbert transform over the full segment. For a waveform with $N$ samples,
\begin{equation}
\mathrm{ENV}
=\sum_{e\in\{L,R\}}
\left(
\frac{1}{N}\sum_n
\left(\left|\mathcal{A}(\hat{x}_e)[n]\right|
-\left|\mathcal{A}(x_e)[n]\right|\right)^2
\right)^{1/2}.
\end{equation}
We evaluate the envelope difference separately for each ear and sum the two errors.

\paragraph{Deep perceptual audio metric (DPAM)}
We compute DPAM~\cite{dpam} with the released CDPAM implementation~\cite{cdpam}, following the evaluation procedure of previous Replay-NVAS work. Both waveforms are quantized to 16-bit PCM, downmixed to mono by averaging the ears, and resampled to $22.05\,\mathrm{kHz}$. CDPAM uses the ground-truth signal as its reference. Because CDPAM operates on mono audio, DPAM does not directly evaluate binaural spatial cues. We report LRE separately to quantify interaural level balance.

\section{Field Construction and Queries}
\label{sec:supp_field}

\begin{figure*}[t]
\centering
\includegraphics[width=\textwidth]{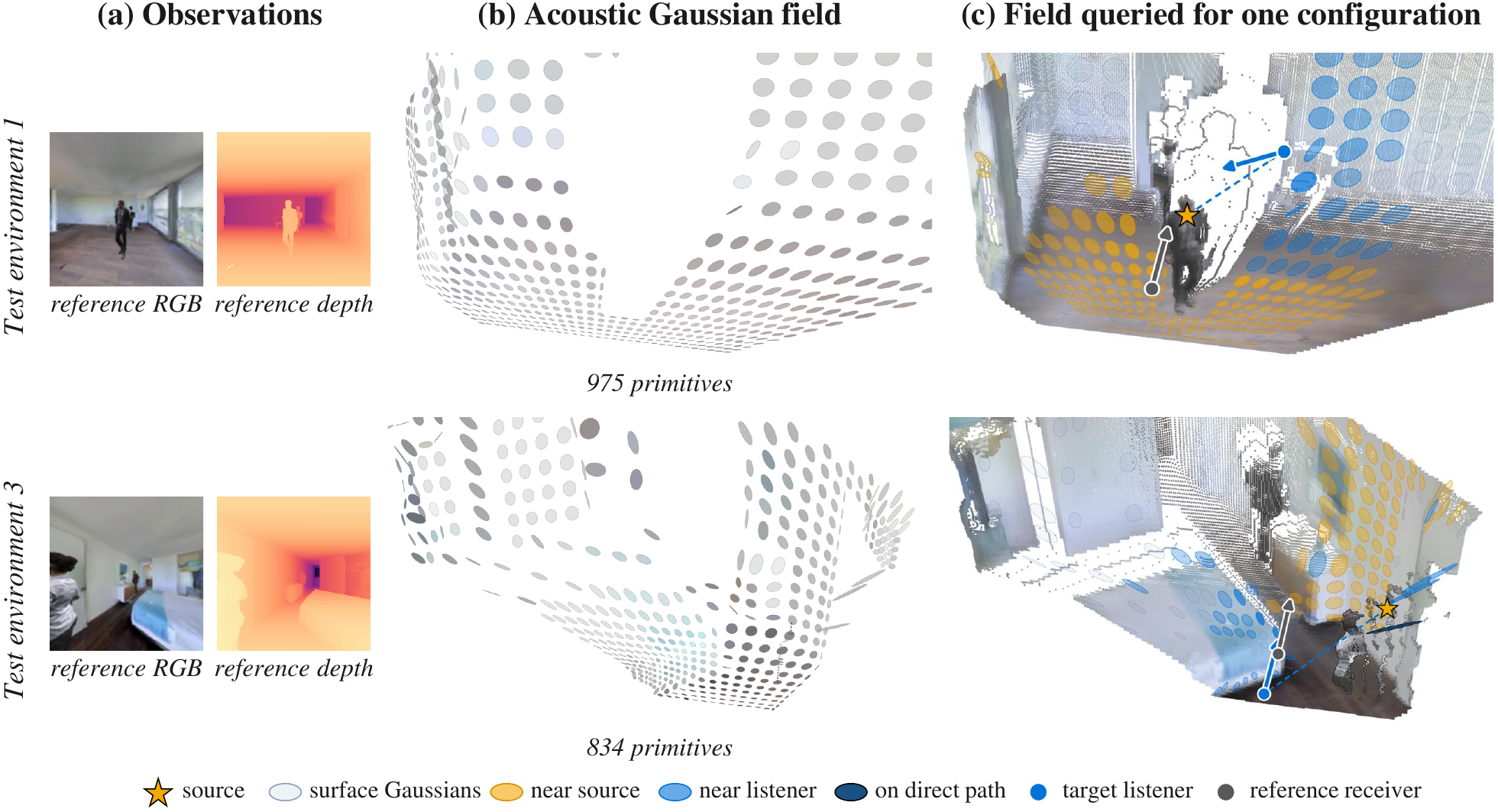}
\caption{\textbf{Field construction and querying on SoundSpaces-NVAS} in two test environments. \textbf{(a)} Reference RGB-D images used to construct the fields. \textbf{(b)} Surface-aligned primitives rendered as planar Gaussians at one standard deviation, coloured by mean scene appearance. \textbf{(c)} Back-projected depth with primitives involved in source- and listener-centred pooling and direct-path transmittance highlighted. The grey marker shows the reference receiver. Surfaces hidden from the reference view, including those behind the speaker, are not represented. Ceilings are omitted to reveal the scene layout.}
\label{fig:supp_field_soundspaces}
\end{figure*}

\begin{figure*}[t]
\centering
\includegraphics[width=\textwidth]{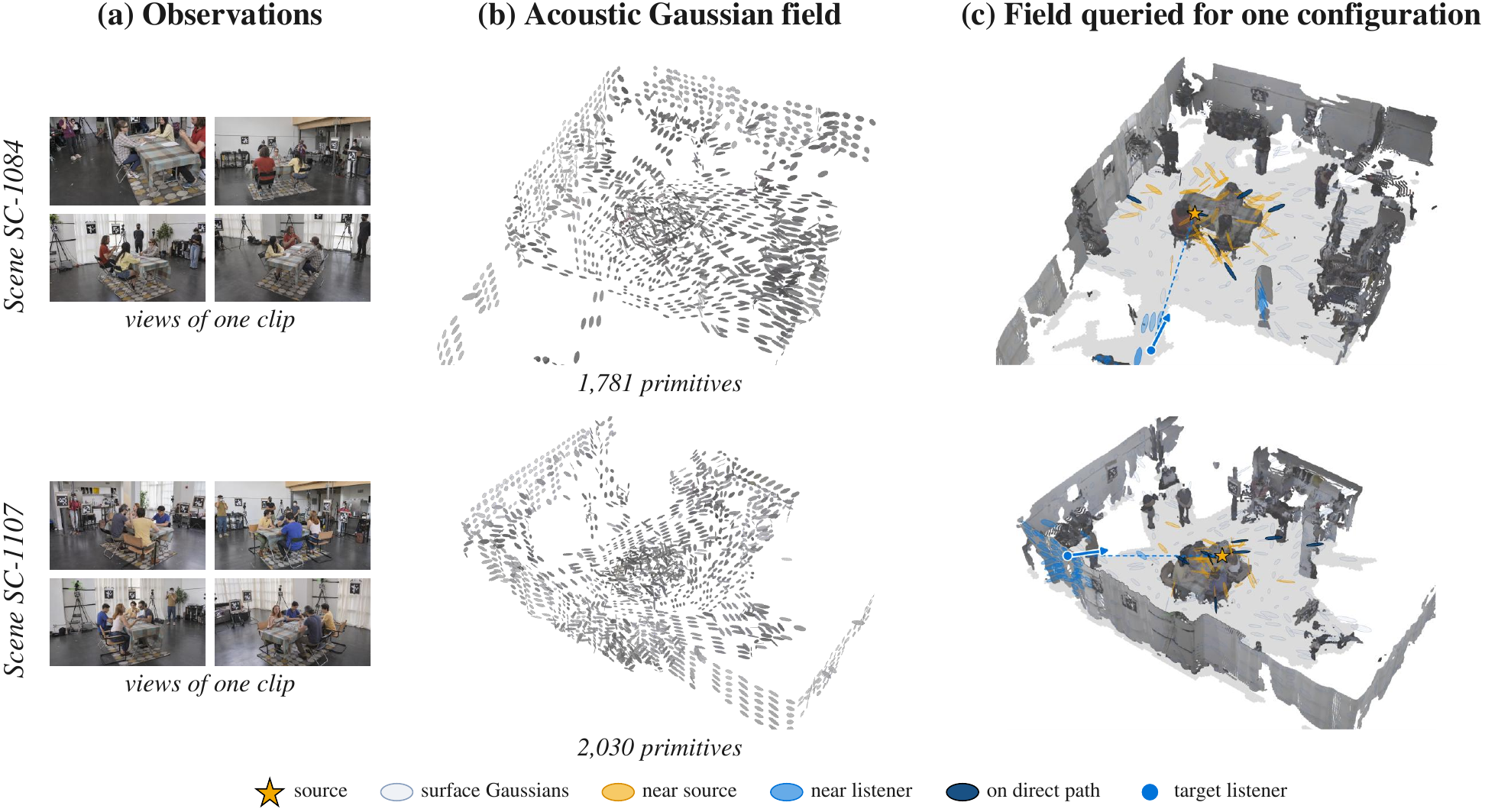}
\caption{\textbf{Field construction and querying on Replay-NVAS} in two test scenes. \textbf{(a)} Four camera views from the clip used for reconstruction. \textbf{(b)} Gaussian primitives after confidence filtering and voxel fusion, shown at one standard deviation in their mean colour. \textbf{(c)} Dense reconstructions from the same views, used only for visualization, with queried primitives highlighted for a triangulated talker and target receiver. Ceilings are omitted for clarity.}
\label{fig:supp_field_replay}
\end{figure*}

\begin{figure*}[t]
\centering
\includegraphics[width=\textwidth]{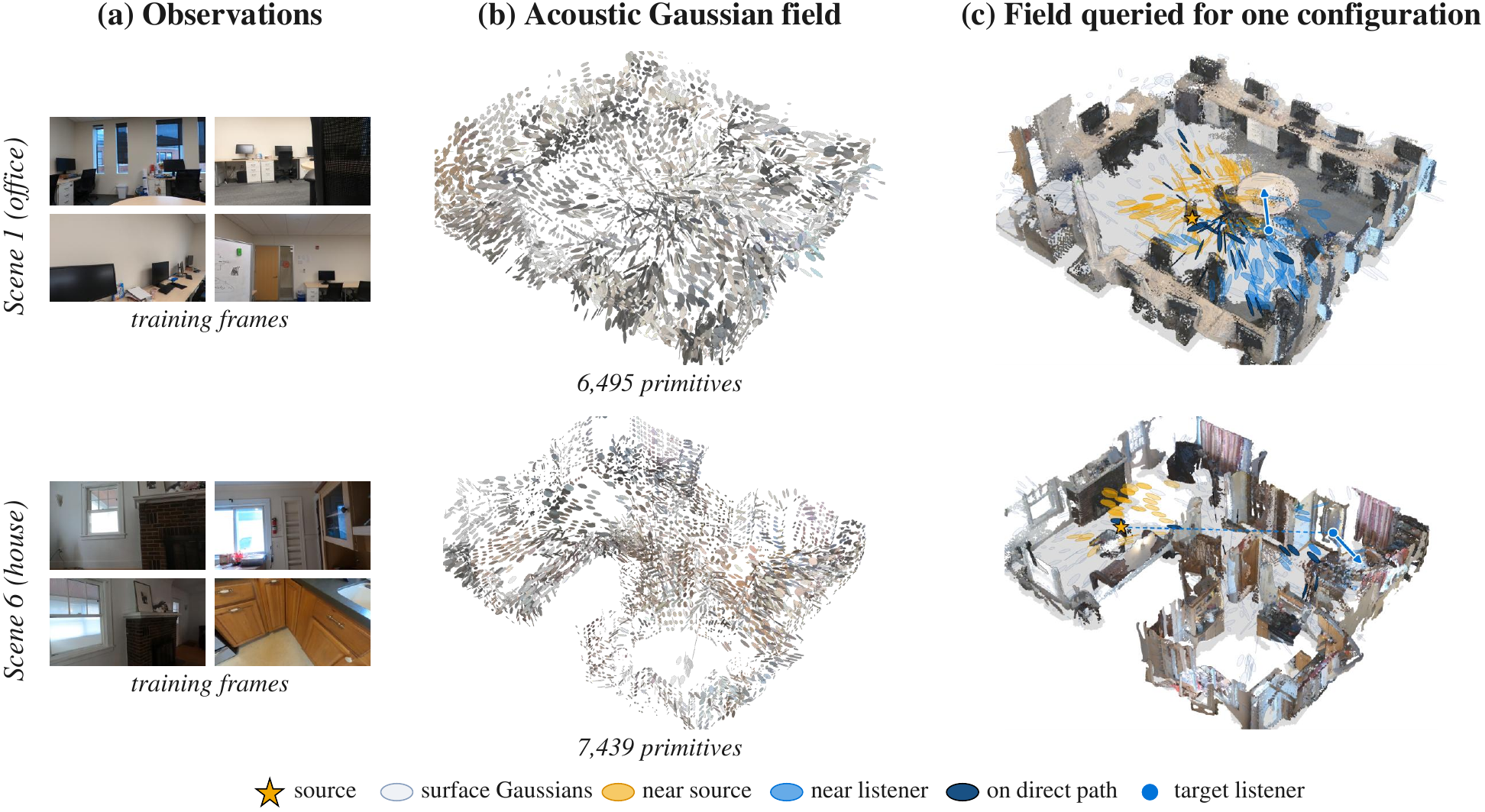}
\caption{\textbf{Field construction and querying on RWAVS} in an office and a house. \textbf{(a)} Four of the $48$ training frames used for reconstruction. \textbf{(b)} Surface-aligned Gaussians rendered at one standard deviation in their mean colour. \textbf{(c)} Dense reconstructions from the training frames, shown only for visualization, with queried primitives highlighted at a held-out listener pose. In the house, several walls cross the direct source--listener path. Ceilings are omitted for clarity.}
\label{fig:supp_field_rwavs}
\end{figure*}

We detail dataset-specific Gaussian construction, source localization, and the spatial queries introduced in Secs.~3.2 and 3.3 of the main paper. Figures~\ref{fig:supp_field_soundspaces}--\ref{fig:supp_field_rwavs} show fields and queries in two scenes from each dataset. For visualization, primitives are colored by scene appearance rather than learned acoustic attributes.

\subsection{Primitive Construction}

\paragraph{SoundSpaces-NVAS}
The SoundSpaces-NVAS field is constructed from the reference RGB-D image of each sample. The input resolution is $256\times256$, with a $120^\circ$ field of view and 8-bit depth values covering up to $10\,\mathrm{m}$. We exclude pixels inside speaker bounding boxes expanded by four pixels, to avoid modelling the speakers as scene surfaces. The depth map is divided into $8\times8$-pixel patches, giving at most $32\times32=1{,}024$ candidate primitives. A patch with at least $16$ valid depth pixels is back-projected and fitted with a planar Gaussian as described in Sec.~3.2 of the main paper. Its normal is oriented towards the reference camera, and its valid-depth fraction provides the confidence feature $\nu_k$. A lightweight convolutional encoder extracts appearance features $\boldsymbol\phi_k$ from the reference image resized to $128\times128$. Its $32\times32$ output grid aligns with the depth patches. Since only one view is available, each sample has its own field in the reference-camera frame.

\paragraph{Replay-NVAS}
Because the Replay-NVAS receiver rig is fixed, we reconstruct one field per scene and reuse it across clips. We run VGGT~\cite{vggt} jointly on the seven or eight camera views of a single clip to estimate depth, per-pixel confidence, and camera poses. The predicted camera centers are aligned to the dataset centers with a closed-form similarity transform, and predicted camera up-directions determine the gravity alignment. We recover metric scale by assuming a camera height of $1.5\,\mathrm{m}$. We estimate the floor as the third percentile of the heights of confident reconstructed points below the cameras. Primitives are fitted to $14\times14$-pixel patches, matching the VGGT backbone. We discard primitives below the scene's 25th confidence percentile and fuse the views by keeping the most confident primitive in each $0.2\,\mathrm{m}$ voxel. This produces $1{,}593$--$2{,}344$ primitives per scene (median $1{,}978$). The scene-standardized confidence is used as $\nu_k$, and the patch mean color as $\boldsymbol\phi_k$.

\paragraph{RWAVS}
RWAVS uses the same multi-view procedure, applied to $48$ frames sampled uniformly over the training portion of each scene. We align the reconstruction to the provided camera poses without using any held-out evaluation frames. The resulting fields contain $4{,}676$--$25{,}390$ primitives per scene (median $6{,}645$).

\subsection{Source Localization}

Source positions are obtained from the observations available in each dataset. For SoundSpaces-NVAS, the speaker bounding-box height provides a depth estimate under a body-height prior of $1.48\,\mathrm{m}$ fitted on the training environments. The horizontal center of the box determines the lateral position, and the source is placed at the height of the reference camera.

For Replay-NVAS, we estimate the talker's head position from annotated speaker boxes in the reference cameras, excluding the target view. At $200\,\mathrm{ms}$ intervals, we choose the active-speaker identity on which at least $75\%$ of reference cameras agree. We use the top of the box as a head-location estimate and triangulate from at least three views, or two when only two valid observations are available. Valid positions are averaged over the clip, with the scene-level mean used when triangulation fails. The dataset provides the boxes and speaker identities. RWAVS directly provides the position of its static loudspeaker.

\subsection{Query Parameters}

\paragraph{Transmittance and spatial pooling}
All three datasets use the same Gaussian-query parameters. Direct-path transmittance uses a footprint widening factor of $\zeta=1.25$ in Eq.~(3) of the main paper. A primitive contributes only when the segment crosses its plane at $\lambda_k\in(0.02,0.98)$ and the intersection is not nearly parallel to that plane. Before computing log-transmittance, we clamp $\alpha_{k,i}\gamma_k$ to $0.999$. The endpoint pooling radii are $\rho\in\{1,2\}\,\mathrm{m}$ with $\epsilon=10^{-3}$. Directional pooling uses $\delta=0.5\,\mathrm{m}$.

\paragraph{Single-view visibility descriptors}
On SoundSpaces-NVAS, a single depth image covers only part of the scene. The full-model pose descriptor therefore includes two statistics for the source--listener segment. These record the fraction of the segment inside the observed region and the length of the unobserved portion.

\paragraph{Source-aware visibility on RWAVS}
On RWAVS, we select wall primitives using three geometric criteria. The absolute vertical component of the normal must be below $0.3$ (within approximately $17^\circ$ of the horizontal plane), the center must be $1$--$2.2\,\mathrm{m}$ above the floor, and the horizontal distance to the source must exceed $0.5\,\mathrm{m}$. We assign these primitives fixed opacity $\bar\alpha=0.5$. Source and listener positions are projected onto a horizontal plane $1.6\,\mathrm{m}$ above the floor. Around the listener, we place probes in $32$ directions at radii $\{0.5,1,1.5,2,3,4.5\}\,\mathrm{m}$. Equation~(8) of the main paper uses $\delta=0.5\,\mathrm{m}$ and $\epsilon=10^{-4}$. Together with the direct-path value, the $32\times6$ probe measurements give a $193$-dimensional descriptor. This visibility descriptor uses fixed-opacity geometry, not learned acoustic attributes.

The constructed field is reusable across source--listener configurations without per-scene Gaussian optimization. For fixed query directions and radii, the query cost scales linearly with the number of primitives.

\section{Additional Qualitative Results}
\label{sec:supp_qual}

\begin{figure*}[t]
  \centering
  \includegraphics[width=\textwidth]{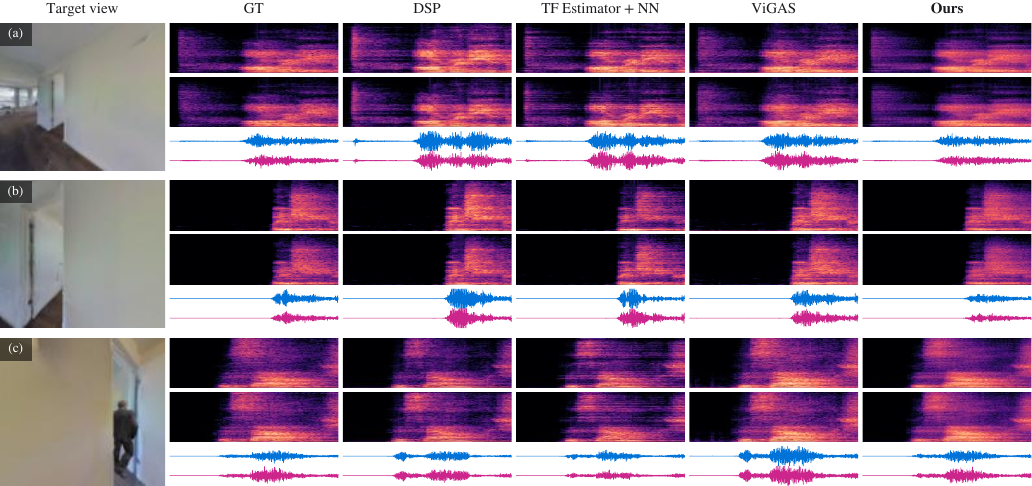}
  \caption{\textbf{Additional qualitative results on SoundSpaces-NVAS.} Examples (a)--(c) show the target view, left- and right-ear log-magnitude spectrograms, and binaural waveforms for each method. Spectrograms use the benchmark STFT and a common colour scale extending $70\,\mathrm{dB}$ below the ground-truth peak within each example. The left (blue) and right (magenta) waveforms share an amplitude scale. The test samples are 7009, 7351, and 2718, respectively. TF Estimator + NN uses a regenerated training database of the same size and construction as the main evaluation. Its per-example MAG differs from the evaluated values by at most $7\%$.}
  \label{fig:supp_qual_ss}
\end{figure*}

\begin{figure*}[t]
  \centering
  \includegraphics[width=\textwidth]{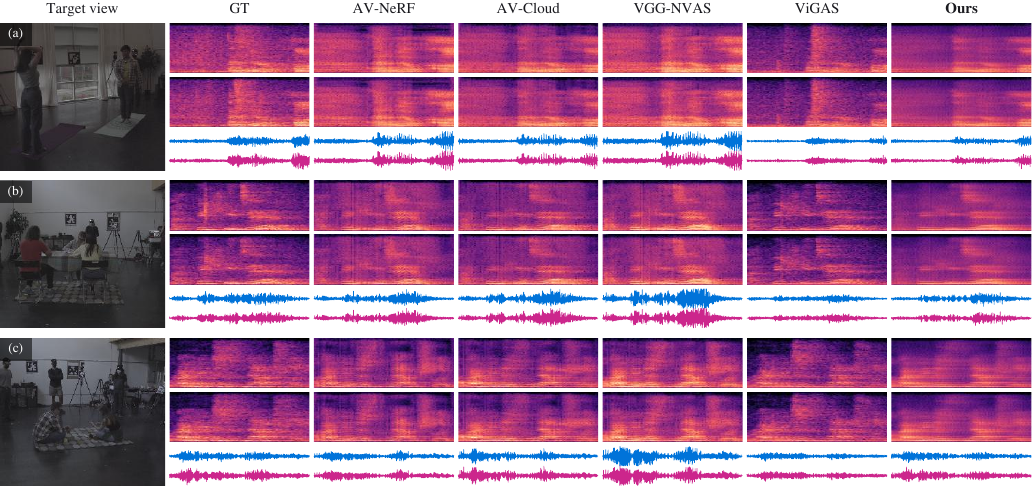}
  \caption{\textbf{Additional qualitative results on Replay-NVAS.} The layout and display conventions follow Fig.~\ref{fig:supp_qual_ss}. The examples are SC-1052 (clip 44, camera 4), SC-1084 (clip 49, camera 8), and SC-1074 (clip 99, camera 3).}
  \label{fig:supp_qual_replay}
\end{figure*}

\begin{figure*}[t]
  \centering
  \includegraphics[width=\textwidth]{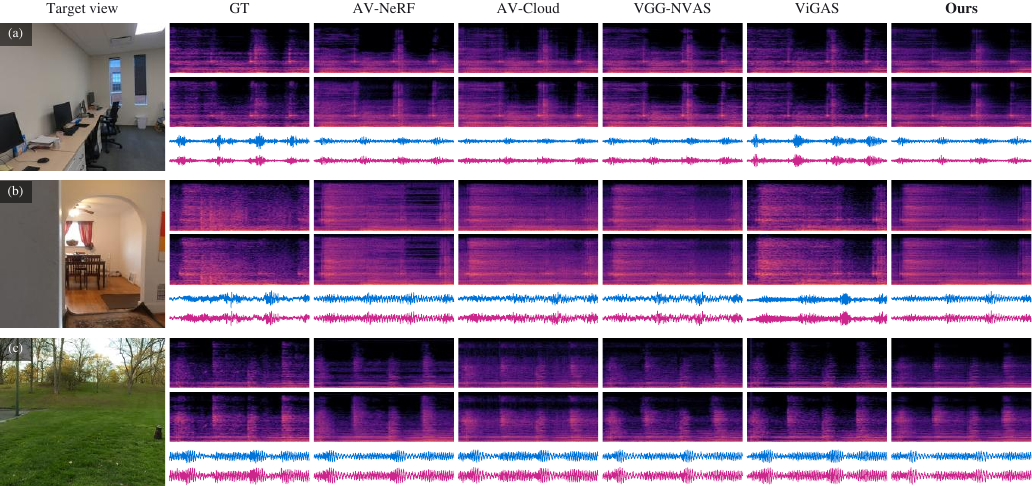}
  \caption{\textbf{Additional qualitative results on RWAVS.} We use the layout of Fig.~\ref{fig:supp_qual_ss} with the RWAVS STFT. The examples come from scene 1 (keyframe 584, office), scene 6 (keyframe 120, house), and scene 12 (keyframe 430, outdoor).}
  \label{fig:supp_qual_rwavs}
\end{figure*}

Figures~\ref{fig:supp_qual_ss}--\ref{fig:supp_qual_rwavs} provide three additional qualitative examples per benchmark. For every example, we show the target view, left- and right-ear log-magnitude spectrograms, and binaural waveforms of the ground truth, AcouSplat, and the baselines from the corresponding quantitative table. The examples come from the evaluated test sets and use the same model configurations, inputs, and waveform reconstruction procedures as in the main experiments. The only exception is the regenerated TF Estimator + NN training database, as explained in Fig.~\ref{fig:supp_qual_ss}.

The most visible differences in these examples concern spectral energy and interaural level balance. For SoundSpaces-NVAS, the baselines overestimate the received level by several decibels in Fig.~\ref{fig:supp_qual_ss}(a,b), while AcouSplat follows the target energy envelope more closely. In the Replay-NVAS examples, VGG-NVAS tends to predict too much energy and ViGAS too little. AcouSplat more closely matches the target spectral envelope and interaural balance in these examples. In the RWAVS examples, the improvement is particularly clear in left--right balance, as in Fig.~\ref{fig:supp_qual_rwavs}(a), where the source is to one side of the listener.

The examples also reveal limitations. AcouSplat underestimates overall level in Fig.~\ref{fig:supp_qual_replay}(a) and can smooth short transients. For example, ViGAS retains some transient structure more faithfully in Fig.~\ref{fig:supp_qual_rwavs}(a). This may be related to magnitude-domain synthesis, although the visualizations do not isolate the cause.

\end{document}